\documentclass[11pt,a4paper]{amsart}
\usepackage[T1]{fontenc}
\usepackage[utf8]{inputenc}
\usepackage{lmodern,amsmath,mathtools,amssymb,amsthm,geometry,booktabs,hyperref,xcolor}
\usepackage[ruled,vlined,linesnumbered]{algorithm2e}
\usepackage{tikz,flafter}
\usetikzlibrary{arrows.meta,positioning,backgrounds}
\tikzset{
  graphvertex/.style={circle,draw,fill=white,inner sep=1pt,minimum size=6.7mm,font=\small},
  grapharc/.style={-{Stealth[length=2mm,width=1.4mm]},semithick},
  graphheavy/.style={grapharc,dashed,black!75},
  graphfocus/.style={grapharc,very thick},
  graphreport/.style={grapharc,densely dotted,thick},
  graphlabel/.style={font=\footnotesize,fill=white,inner sep=1.2pt},
  graphpanel/.style={font=\small\bfseries,align=center}
}
\hypersetup{colorlinks=true,linkcolor=blue!50!black,citecolor=blue!50!black,urlcolor=blue!50!black,pdftitle={Essential-edge-sensitive algorithms for all-pairs shortest paths in the path-comparison model}}

\newtheorem{theorem}{Theorem}[section]
\newtheorem{lemma}[theorem]{Lemma}
\newtheorem{corollary}[theorem]{Corollary}
\newtheorem{proposition}[theorem]{Proposition}
\theoremstyle{definition}
\newtheorem{definition}[theorem]{Definition}
\theoremstyle{remark}
\newtheorem{remark}[theorem]{Remark}

\newcommand{\ds}[1]{\mathsf{#1}}
\newcommand{\dist}{\operatorname{dist}}
\newcommand{\hop}{\operatorname{hop}}
\newcommand{\Top}{\operatorname{top}}
\newcommand{\Ess}{\mathcal{E}^{*}}
\newcommand{\StrictEss}{\mathcal{E}^{\dagger}}
\newcommand{\rank}{\operatorname{rank}}
\DeclareRobustCommand{\algname}[1]{%
  \ifmmode\text{\normalfont\scshape #1}%
  \else{\normalfont\scshape #1}\fi}
\newcommand{\PRR}{\algname{pr\&r}}
\newcommand{\EPRR}{\algname{epr\&r*}}
\DeclareMathOperator{\ld}{ld}
\DeclareMathOperator{\vk}{vk}
\DeclareMathOperator{\pk}{pk}
\DeclareMathOperator{\ck}{ck}
\newcommand{\QuotG}{\widehat{G}}
\newcommand{\LexWeight}{\widetilde{w}}
\newcommand{\Depth}{\eta}
\newcommand{\BiDepth}{\eta^{\pm}}
\newcommand{\MaxPi}{\widetilde{\pi}}
\newcommand{\MaxLd}{\mathop{\widetilde{\ld}}\nolimits}
\newcommand{\MaxVk}{\mathop{\widetilde{\vk}}\nolimits}
\newcommand{\MaxPk}{\mathop{\widetilde{\pk}}\nolimits}
\newcommand{\MaxRank}{\mathop{\widetilde{\rank}}\nolimits}

\SetKwProg{Proc}{procedure}{}{}

\makeatletter
\renewcommand{\paragraph}{\@startsection{paragraph}{4}{\z@}%
  {\smallskipamount}{-0.75em}{\normalfont\bfseries}}
\makeatother

\title[Essential-edge-sensitive APSP]{Essential-edge-sensitive algorithms for all-pairs shortest paths in the path-comparison model}
\author{Domenico Cantone}
\author{Stefano Savino}
\address{Department of Mathematics and Computer Science, University of Catania, Catania, Italy}
\hypersetup{pdfauthor={Domenico Cantone and Stefano Savino}}
\date{}

\begin{document}

\begin{abstract}
For a simple weighted digraph with $n$ vertices and $m$ edges, let $m^*$ count the edges that are shortest paths between their endpoints, including ties. By restricting the propagation of \algname{Pruned Report-and-Run} to such edges, we obtain an algorithm that computes canonical all-pairs shortest paths for non-negative weights in $\mathcal{O}(n^2+nm^*+m\log(m+1))$ deterministic time and $\mathcal{O}(n^2+m)$ space in the path-comparison model. For non-negative weights without zero-weight cycles, a lexicographic reweighting yields a maximum-hop variant in which $m^*$ in this bound is replaced by the number $m_0$ of edges that are the unique shortest paths between their endpoints. In the presence of zero-weight cycles, contraction gives a corresponding bound for computing shortest-path trees, in terms of the strictly essential edges of the quotient; a bound of this form in terms of $m_0$ alone is impossible, since cubic comparison complexity can occur even for $m_0=0$. We extend the algorithm to real weights without negative cycles using symbolic potentials, and study how to avoid sorting the entire edge set by means of subgraph certificates, adaptive prefix selection and batch certification. The resulting bounds are quadratic on several families with sparse essential subgraphs, while the batch procedures can require linearly many rounds, even when followed by a final repair.
\end{abstract}

\maketitle

\section{Introduction}\label{sec:intro}
The all-pairs shortest-path (APSP) problem asks for a shortest path between each reachable ordered pair of vertices of a weighted directed graph. Let $G\coloneqq (\mathcal{V},\mathcal{E},w)$ be a simple loopless digraph with $n\coloneqq |\mathcal{V}|$ vertices and $m\coloneqq |\mathcal{E}|$ edges. An edge is \emph{essential} if it is itself a shortest path between its endpoints, and \emph{strictly essential} if it is the unique such path (paths are taken to be simple). We denote the respective numbers of edges by $m^*$ and $m_0$. Even in a dense graph, the subgraph consisting of the essential edges may be sparse. The problem is to exploit this sparsity without knowing the essential edges in advance.

For non-negative weights, the time bound of \algname{Hidden Paths}~\cite{KKP93} is $\mathcal{O}(nm^*+n^2\log n)$. The corresponding bound in terms of $m_0$ for positive weights is attained by \algname{short}~\cite{McG95} and \algname{branchchecking}~\cite{Dui05}. Brodnik and Grgurovi\v{c}~\cite{BG12,BG17,Grg25} exploit dependencies among shortest-path lists and reduce APSP to single-source shortest-path (SSSP) computations on smaller auxiliary graphs.

\algname{Report-and-Run}~\cite{KK26} and \algname{Pruned Report-and-Run} (\PRR)~\cite{KKM26} replace global minimum extractions by synchronous reporting among the single-source computations. The latter runs in $\mathcal{O}(n^2+nm)$ time for non-negative weights in the path-comparison model. Its initial reporting phase, however, scans all edges in every round.

We develop an essential-edge-sensitive variant (\EPRR) of \PRR{} in which each source maintains a list of outgoing edges already identified as essential and considers only one direct candidate with unsettled head in each round. The main difficulty is to prevent a non-essential direct candidate from initiating a sequence of reports before a lighter canonical path is discovered. Ordering the direct candidates by weight resolves this difficulty and gives the deterministic time bound $\mathcal{O}(n^2+nm^*+m\log(m+1))$, with space $\mathcal{O}(n^2+m)$ (Theorem~\ref{thm:time}). We examine the role of this order and then extend the method to strictly essential edges and to real weights without negative cycles. Zero-weight cycles require special treatment: Proposition~\ref{prop:zerolb} excludes a bound of the same form in terms of $m_0$ alone.

The sorting term can still prevent a quadratic bound when $m$ is large and $m^*$ is small. This raises the question of how much of the input must be ordered to identify the essential subgraph. Sections~\ref{sec:cert} and~\ref{sec:rounds} develop certificates and repair procedures for candidate subgraphs, with bounds depending on the positions of essential edges in ordered incidence lists and on the number of certification rounds. For directed acyclic graphs (DAGs), Hengirmen and Y\i ld\i z~\cite{HY26} obtain a sharper sorting-free bound by exploiting a topological ordering; Section~\ref{sec:related} discusses its relation to our results.

\section{Preliminaries}\label{sec:prelim}

We use $\coloneqq$ for mathematical definitions, $\gets$ for algorithmic assignments (including initialisation and updates), and $=$ for equalities and equality tests. Data structure identifiers are typeset in sans-serif font; names of algorithms, procedures and named algorithmic phases are typeset in small capitals.

\smallskip\noindent\textbf{Weights.}
We assume $n\geqslant1$ and real edge weights 
\[
w\colon \mathcal{E}\to\mathbb{R}.
\]
We use $w(u,v)$ for $w((u,v))$ when $(u,v)\in \mathcal{E}$. 
A path has no repeated vertices, whereas a walk may repeat vertices; the empty path at a vertex has weight and length zero. For a walk $\rho$, $w(\rho)$ is the sum of its edge weights and $|\rho|$ its number of edges. Write $\mathcal{R}(s)$ for the vertices reachable from $s$ (including $s$), $\deg^+(v)$ and $\deg^-(v)$ for the out- and in-degrees, and $\dist(s,v)$ for the shortest-path distance, with $\dist(s,v)\coloneqq +\infty$ when $v\notin \mathcal{R}(s)$. We denote the maximum out-degree by $\Delta^+\coloneqq\max_{v\in\mathcal{V}}\deg^+(v)$. Unless stated otherwise, the weights are non-negative.

If the original input has parallel edges, retain one minimum-weight representative per ordered pair (breaking ties by edge identifier); reject any negative self-loop before discarding loops. This costs $\mathcal{O}(n^2+m_{\mathrm{in}})$ time and space $\mathcal{O}(n^2+m_{\mathrm{in}})$, where $m_{\mathrm{in}}$ counts original edges. All subsequent edge parameters concern the reduced graph, and $m_{\mathrm{in}}$ must be added to the time bound when reduction is needed.

\smallskip\noindent\textbf{Comparison.}
The path-comparison model~\cite[Definition~6]{KKP93}, in the form of~\cite[Section~1.2]{KKM26}, permits comparisons of weights of two represented walks with arbitrary endpoints (including walks with cycles and empty walks), constant-time concatenation by references, and ordinary unit-cost operations on indices and pointers; weights themselves are not numerical inputs to the algorithm. The output consists of a predecessor matrix for the canonical paths specified next and the set of essential edges. Throughout, computing distances in the path-comparison model means computing paths representing those distances; numerical distances can also be returned in the comparison--addition model.

To make the output unique and the paths compatible under restriction to subpaths, we use the following tie-breaking rule. Vertices are labelled by distinct identifiers in $\{1,\ldots,n\}$, and we identify a vertex with its identifier in lexicographic comparisons. For $v\in \mathcal{R}(s)$, let $\hop(s,v)$ be the minimum number of edges of a shortest $s$--$v$ path. We define the \emph{lexicographic distance} and the \emph{vertex key}, respectively, by
\[
\ld(s,v)\coloneqq (\dist(s,v),\hop(s,v))
\quad\text{and}\quad 
\vk(s,v)\coloneqq (\ld(s,v),v).
\]
Pairs and keys are compared lexicographically; appending an edge $e$ adds $(w(e),1)$ to the weight--length pair. The \emph{minimum-hop canonical path} $\pi(s,v)$ (or simply the canonical path) is the path that is lexicographically minimum in weight, number of edges and reversed vertex sequence. For $v\in \mathcal{R}(s)\setminus\{s\}$, define the \emph{canonical path key}
\[
\pk(s,v)\coloneqq (\ld(s,v),v,p),
\]
where $p$, the canonical predecessor, is the minimum identifier $x\in \mathcal{R}(s)$ such that 
\[
(x,v)\in \mathcal{E} 
\quad\text{and}\quad 
\ld(s,x)+(w(x,v),1)=\ld(s,v).
\]
For unreachable vertices we set $\ld(s,v)$ and $\vk(s,v)$ to $+\infty$. The predecessor matrix has entry $p$ for each reachable pair of distinct vertices and \texttt{nil} otherwise.

\begin{lemma}[Subpath closure]\label{lem:subpath}
Every subpath of $\pi(s,t)$ is canonical between its endpoints. This also holds for arbitrary real weights in the absence of negative cycles.
\end{lemma}
\begin{proof}
Suppose a subpath is not canonical. Replacing it by the canonical path between its endpoints improves the weight, the number of edges or, if both agree, the reversed vertex sequence of the whole walk. If the replacement creates a repeated vertex, removal of a closed subwalk cannot increase the weight and strictly reduces the number of edges. In either case this contradicts the optimality of the original path under the tie-breaking rule.
\end{proof}

\begin{definition}
An edge $(x,t)$ is \emph{essential} if 
\[
\pi(x,t)=(x,t).
\]
We write $\Ess$ for the set of essential edges, 
\[
m^*\coloneqq |\Ess| 
\quad\text{and}\quad 
G^*\coloneqq (\mathcal{V},\Ess,w).
\]
\end{definition}
For a simple loopless graph without negative cycles the following are equivalent for an edge $(x,t)$: 
\begin{itemize}
    \item it lies on a shortest path; 
    \item $w(x,t)=\dist(x,t)$; 
    \item $\pi(x,t)=(x,t)$. 
\end{itemize}
The first two are equivalent by optimality of subpaths, and if $w(x,t)=\dist(x,t)$ the edge is a shortest path with one edge, which the tie-break prefers. Hence $m^*$ counts optimal edges in the sense used in~\cite{KKP93}, and by Lemma~\ref{lem:subpath} every edge of a canonical path is essential.

\paragraph{Strictly essential edges.} Following McGeoch~\cite[Section~1]{McG95} and Duin~\cite[Section~1]{Dui05}, we call an edge strictly essential if it is itself the unique shortest path between its endpoints. Here paths are simple: when zero cycles exist, a walk repeating a vertex is not an alternative path in this definition. Write $\StrictEss$ for this set and $m_0\coloneqq |\StrictEss|$. Thus $\StrictEss\subseteq \Ess$, with equality if every optimal edge has no alternative path of equal weight. The distinction can be substantial: on the complete acyclic digraph with vertices $0,\ldots,n-1$ and weights $w(i,j)=j-i$ for $i<j$, only the $n-1$ consecutive edges are strictly essential, but all $n(n-1)/2$ edges belong to $\Ess$. A subgraph preserving all distances need not contain $\Ess$; one preserving our canonical paths must contain it, because each essential edge is itself a canonical path.

The synchronous algorithm processes vertices in order of increasing $\vk(s,\cdot)$, independently at each source. Its propagation rule rests on a comparison of the positions of a target in the orders of different sources. For $t\in \mathcal{R}(s)$, define its rank from $s$ by 
\[
\rank_s(t)\coloneqq 1+|\{z\in \mathcal{R}(s):\vk(s,z)<\vk(s,t)\}|.
\]

\begin{lemma}[Rank monotonicity]\label{lem:rank}
If $u$ lies on $\pi(s,t)$ and $\vk(u,z)<\vk(u,t)$, then 
\[
\vk(s,z)<\vk(s,t).
\]
In particular $\rank_u(t)\leqslant\rank_s(t)$. Along a canonical path to $t$ these ranks are nonincreasing, ending at $\rank_t(t)=1$ for non-negative weights.
\end{lemma}
\begin{proof}
Subpath closure gives 
\[
\ld(s,t)=\ld(s,u)+\ld(u,t).
\]
Concatenating the canonical paths from $s$ to $u$ and from $u$ to $z$ gives a walk; deleting closed subwalks cannot increase its weight--length pair. Hence 
\[
\ld(s,z)\leqslant\ld(s,u)+\ld(u,z).
\]
If $\ld(u,z)<\ld(u,t)$, additivity yields $\ld(s,z)<\ld(s,t)$. Otherwise the hypothesis gives equality of the two pairs from $u$ and $z<t$ in identifier order; thus $\vk(s,z)<\vk(s,t)$ also in this case.
\end{proof}

\section{The essential-edge-sensitive algorithm}\label{sec:algo}
To propagate a shortest-path candidate along a multi-edge canonical path, it suffices to report its last edge to sources that have already found suitable prefixes. Rank monotonicity (Lemma~\ref{lem:rank}) identifies the sources for which this is possible. Single-edge paths, which have no nonempty proper prefix, must be supplied separately. This distinction underlies the two parts of the reporting phase.

The algorithm proceeds in $n-1$ synchronous rounds, starting with the empty path settled at each source. A vertex is settled from a source when its canonical path has been determined. A round consists of a \algname{Report} phase, which generates candidates without changing the settled sets, and a \algname{Run} phase, which settles at most one vertex per source.

\subsection{Data structures and procedures}
Indices and superscripts retain their usual mathematical notation.

For each source $s$, let $\ds{L}[s]$ list settled vertices in increasing order of $\vk(s,\cdot)$, and let $\mathcal{S}_s$ be its vertex set, represented by a Boolean row. For $x\in \mathcal{S}_s$ only, we assign $\ds{D}[s,x]\gets \ld(s,x)$ and store the predecessor and first successor in $\ds{P}[s,x]$ and $\ds{Succ}[s,x]$, respectively. The matrix $\ds{P}$ is initially \texttt{nil}; the diagonal entries of $\ds{P}$ and $\ds{Succ}$ are \texttt{nil} throughout. In the path-comparison model $\ds{D}$ represents the settled path and its length, rather than its numerical weight.

A candidate for $s$ is an immutable entry with \emph{candidate key}
\[
\ck(s,e)\coloneqq (\ds{D}[s,x]+(w(x,t),1),t,x),\qquad e=(x,t),\ x\in \mathcal{S}_s,\ t\notin \mathcal{S}_s.
\]
It represents the walk obtained by appending $e$ to the settled canonical path from $s$ to $x$. We also write its key as a four-tuple $(d,\ell,t,x)$, where $(d,\ell)$ is its weight--length pair. The stack $\ds{H}[s]$ of candidates is strictly decreasing from bottom to top and contains each destination at most once. Write $\Top(\ds{H}[s])$ for its top key, taken as $+\infty$ when the stack is empty (in which case no other fields are accessible). The procedure \algname{Submit} (Algorithm~\ref{alg:procs}) accepts a candidate with settled prefix and unsettled destination only when its key is smaller than the current top; we call this comparison the \emph{guard}. Thus a candidate that would improve a conventional tentative label may be discarded. We can dispense with tentative labels because reporting generates the exact next key before the \algname{Run} phase (Lemma~\ref{lem:fp} and Theorem~\ref{thm:correct}).

An outgoing edge $(s,u)$ becomes \emph{certified} when $u$ is settled from $s$ with predecessor $s$. Let $\ds{Cert}[s]$ list these edges; $\ds{cp}[s]$ indexes the weight-sorted outgoing list of $s$ (ties by head identifier). For each edge $e=(s,u)$, $\ds{ptr}[e]$ indexes $\ds{L}[u]$. The list $\ds{C}[x,u]$ holds precisely the sources $s\ne x$ for which $x\in \mathcal{S}_s$ and $\ds{Succ}[s,x]=u$. For fixed $x$, these lists are disjoint: they are the children lists of a partially revealed shortest-path tree directed toward $x$. The lists $\ds{C}$ allow a report from $u$ concerning an edge out of $x$ to reach sources whose canonical paths to $x$ start with $(s,u)$. The stack $\ds{Q}$ holds sources with pending reports, without repetitions.

\begin{figure}[!htbp]
\centering
\begin{tikzpicture}[x=1cm,y=1cm]
  \node[graphvertex] (x) at (0,0) {$x$};
  \node[graphvertex] (t) at (2.5,0) {$t$};
  \node[graphvertex] (u) at (-2.4,0) {$u$};
  \node[graphvertex] (s1) at (-5,1.2) {$s_1$};
  \node[graphvertex] (s2) at (-5,-1.2) {$s_2$};
  \draw[grapharc] (s1) -- (u);
  \draw[grapharc] (s2) -- (u);
  \draw[grapharc] (u) -- node[graphlabel,above] {$\pi(u,x)$} (x);
  \draw[graphfocus] (x) -- node[graphlabel,above] {$e=(x,t)$} (t);
  \draw[graphreport] (u) to[bend right=22] (s1);
  \draw[graphreport] (u) to[bend left=22] (s2);
  \node[font=\small,align=center] at (-5,0) {$\ds{C}[x,u]$};
  \node[font=\footnotesize,align=center] at (-1.9,-1.65) {settled prefixes};
  \node[font=\footnotesize,align=center] at (1.25,-0.65) {last edge};
  \node[draw,rounded corners=2pt,font=\small,inner sep=5pt,align=center] at (0.0,1.55)
    {$\Top(\ds{H}[u])=(d,\ell,t,x)$};
  \draw[thin] (-1.15,1.22) -- (-2.2,0.38);
\end{tikzpicture}
\caption{Candidate propagation in \algname{Additional}. The solid segment from $u$ to $x$ represents the settled path $\pi(u,x)$ (possibly with intermediate vertices); the edges $(s_1,u)$ and $(s_2,u)$ start the settled paths to $x$. If $\ds{C}[x,u]=\{s_1,s_2\}$, the dotted arrows represent the calls $\algname{Submit}(s_i,x,t)$ for $i=1,2$. Each call applies its own guard and unsettled-destination test.}
\label{fig:propagation}
\end{figure}
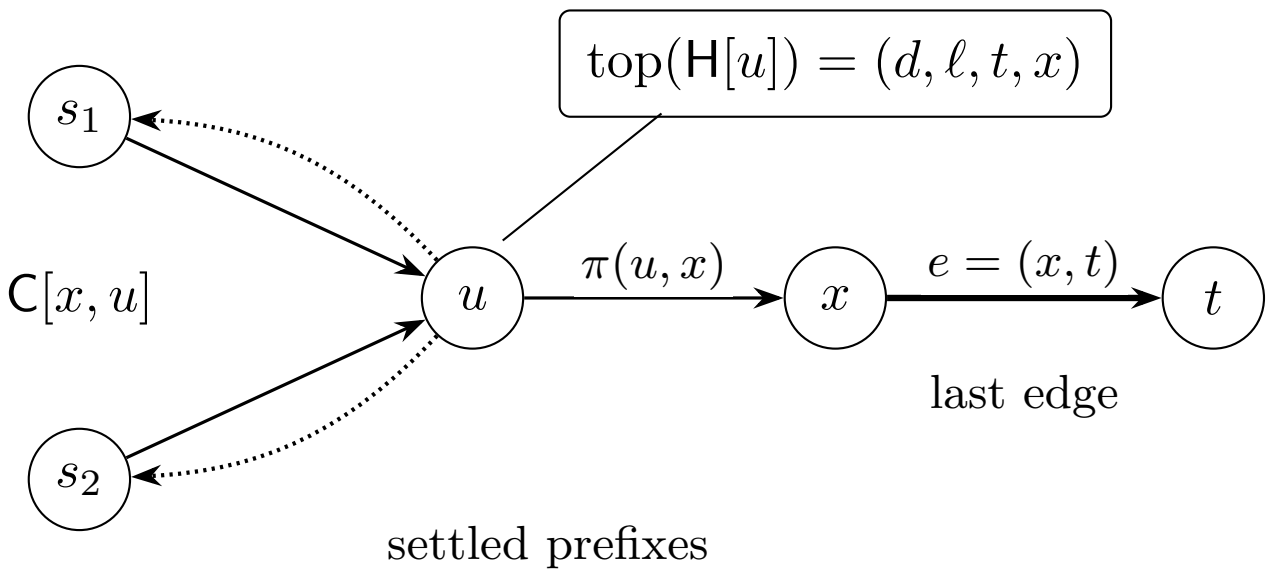

Figure~\ref{fig:propagation} illustrates the propagation of the last edge of a candidate through one of these lists.

In the first part of \algname{Report}, called the certified scan, the algorithm consults the lists of the heads of certified edges. In the second part, the \emph{seed phase}, it considers for each source $s$ the first out-edge $c_s\coloneqq (s,t_s^0)$ with an unsettled head, if one exists. These direct candidates are processed by increasing global rank in the order $(w,\mathrm{head},\mathrm{tail})$. \algname{Additional} is invoked after the certified scan and after each seed; its termination with $\ds{Q}=\emptyset$ is called a fixed point. The only operation that inserts a candidate is \algname{Submit}. A failed submission changes no data. \algname{Additional} propagates the last edge stored in the top entry.

\begin{algorithm}[t]
\caption{Procedures of \EPRR}\label{alg:procs}
\DontPrintSemicolon
\Proc{$\algname{Submit}(s,x,t)$}{
  \If{$x\in \mathcal{S}_s$ and $t\notin \mathcal{S}_s$}{
    $a\gets\ck(s,(x,t))$\;
    \If{$a<\Top(\ds{H}[s])$}{delete the entry for $t$ from $\ds{H}[s]$, if any\;
      push $a$ onto $\ds{H}[s]$; push $s$ onto $\ds{Q}$ if absent\;}
  }
}
\Proc{$\algname{Additional}()$}{
  \While{$\ds{Q}\ne\emptyset$}{
    $u\gets\mathrm{pop}(\ds{Q})$; $(d,\ell,t,x)\gets\Top(\ds{H}[u])$\;
    \lForEach{$s\in \ds{C}[x,u]$}{$\algname{Submit}(s,x,t)$}
  }
}
\Proc{$\algname{Settle}(s)$}{
  $(d,\ell,t,x)\gets\mathrm{pop}(\ds{H}[s])$\;
  $\ds{D}[s,t]\gets(d,\ell)$; $\ds{P}[s,t]\gets x$\;
  $\ds{Succ}[s,t]\gets t$ if $x=s$, else $\ds{Succ}[s,x]$\;
  mark $t$ settled from $s$; append $t$ to $\ds{L}[s]$\;
  append $s$ to $\ds{C}[t,\ds{Succ}[s,t]]$\;
  \lIf{$x=s$}{append $(s,t)$ to $\ds{Cert}[s]$}
}
\end{algorithm}

\begin{algorithm}[t]
\caption{Main algorithm and round of \EPRR}\label{alg:round}
\DontPrintSemicolon
Initialise all lists and stacks empty, indicators \texttt{false}, pointers at the first position and output entries \texttt{nil}\;
Sort the edges by $(w,\mathrm{head},\mathrm{tail})$; build the sorted out-lists and ranks\;
\lForEach{$s\in \mathcal{V}$}{$\ds{D}[s,s]\gets(0,0)$; $\mathcal{S}_s\gets\{s\}$; $\ds{L}[s]\gets[s]$}
\For{$r=1,\ldots,n-1$}{
  \ForEach{$s\in \mathcal{V}$ and $e=(s,u)\in\ds{Cert}[s]$}{
    advance $\ds{ptr}[e]$ in $\ds{L}[u]$ past vertices in $\mathcal{S}_s$\;
    \lIf{$\ds{L}[u][\ds{ptr}[e]]$ exists}{$t\gets\ds{L}[u][\ds{ptr}[e]]$; $\algname{Submit}(s,\ds{P}[u,t],t)$}
    \lElseIf{$\ds{H}[u]\ne\emptyset$}{$(d,\ell,t,x)\gets\Top(\ds{H}[u])$; $\algname{Submit}(s,x,t)$}
  }
  $\algname{Additional}()$\;
  advance each $\ds{cp}[s]$ past settled out-neighbours; if it points to an edge $(s,t_s^0)$, assign $c_s\gets (s,t_s^0)$; otherwise assign $c_s\gets\texttt{nil}$\;
  \ForEach{$c_s\ne\texttt{nil}$ in increasing rank}{
    $\algname{Submit}(s,s,t_s^0)$; $\algname{Additional}()$\;
  }
  \lForEach{$s$ with $\ds{H}[s]\ne\emptyset$}{$\algname{Settle}(s)$}
}
Return $\ds{P}$ and $\ds{Cert}$\;
\end{algorithm}

Algorithms~\ref{alg:procs} and~\ref{alg:round} specify the procedures and the round structure. The certified scan never reads a \texttt{nil} predecessor: for a certified edge $(s,u)$, $u$ is already in $\mathcal{S}_s$, so the first entry $u$ of $\ds{L}[u]$ is skipped. \algname{Additional} is called only with pending sources whose stacks are nonempty; no pops from $\ds{H}$ occur during \algname{Report}. All scans finish before any source settles a new vertex. The stack $\ds{Q}$ is empty at each round boundary. An implementation uses an edge-identifier matrix indexed by $(x,t)$ for constant-time edge lookup, doubly linked stacks and an array indexed by $(s,t)$ for constant-time removal by destination; membership in $\ds{Q}$ is maintained by a Boolean array. Each list append is constant time, and all pointers are monotone. In the comparison--addition implementation, numerical labels for unreachable pairs can be set to infinity at the end.

\subsection{Correctness}\label{sec:correct}
Let $I_r$ be the invariant at the start of round $r$:
\begin{enumerate}
\renewcommand{\theenumi}{\alph{enumi}}
\item\label{inv:order} $\ds{L}[s]$ contains the first $\min(r,|\mathcal{R}(s)|)$ reachable vertices in $\vk(s,\cdot)$ order;
\item\label{inv:canonical} every settled path is canonical, with exact $\ds{D},\ds{P},\ds{Succ}$, and the lists $\ds{C}$ have their stated meaning;
\item\label{inv:certified} $\ds{Cert}[s]$ contains precisely the essential edges $(s,u)$ with $u\in \mathcal{S}_s$;
\item\label{inv:stack} every entry in $\ds{H}[s]$ is $\ck(s,e)$ for an edge from a settled to an unsettled vertex, with at most one entry per destination and decreasing stack order.
\end{enumerate}
$I_1$ follows from initialisation. In analysing round $r$, we assume that $I_r$ holds and write $t_s$ for the next reachable unsettled vertex, when it exists. No settled set changes during \algname{Report}.

\begin{lemma}[Termination and lower bound]\label{lem:term}
\algname{Report} terminates. During \algname{Report}, the top can change only by strictly decreasing pushes, and $\Top(\ds{H}[s])\geqslant\pk(s,t_s)$ whenever $t_s$ exists.
\end{lemma}
\begin{proof}
Every candidate represents a walk with a canonical settled prefix. Removing a nonempty closed subwalk strictly decreases its weight--length pair. The candidate's weight--length pair is therefore no smaller than the optimal pair for its destination. In case of equality the walk is a minimum-hop shortest path, whose predecessor cannot be smaller than the canonical one. Hence it is no smaller than $\pk(s,t_s)$. The finite set of possible keys during \algname{Report} has at most one member per source--edge pair. Each push strictly lowers the top; deleting an old entry for the same destination as the new entry cannot increase the resulting top. \algname{Additional} makes only finitely many pops, since each enqueue requires a push. A source with no reachable unsettled vertex cannot have a finite candidate.
\end{proof}

\begin{lemma}[Single-edge candidates]\label{lem:A}
If $\pi(x,t_x)=(x,t_x)$, then $c_x=(x,t_x)$.
\end{lemma}
\begin{proof}
Any unsettled out-neighbour $v$ preceding $t_x$ in the sorted out-list would satisfy
\[
\vk(x,v)\leqslant((w(x,v),1),v)<((w(x,t_x),1),t_x)=\vk(x,t_x),
\]
contradicting the choice of $t_x$.
\end{proof}

\begin{lemma}[Certified edges suffice]\label{lem:B}
Suppose $\pi(s,t_s)=\langle p_0,\ldots,p_\ell\rangle$. For every $i$ with $t_s\notin \mathcal{S}_{p_i}$, 
\[
t_{p_i}=t_s
\quad\text{and}\quad 
\mathcal{S}_{p_i}=\mathcal{S}_s. 
\]
If also $i\leqslant\ell-2$, then $(p_i,p_{i+1})$ is certified.
\end{lemma}
\begin{proof}
Since $t_s\notin \mathcal{S}_{p_i}$, every vertex in $\mathcal{S}_{p_i}$ precedes $t_s$ from $p_i$, and by Lemma~\ref{lem:rank} it precedes $t_s$ from $s$. Thus $\mathcal{S}_{p_i}\subseteq \mathcal{S}_s$. Both sets have $r$ elements because $t_s$ is reachable and unsettled from both sources, so they are equal. If an unsettled vertex preceded $t_s$ from $p_i$, it too would precede $t_s$ from $s$ and hence belong to $\mathcal{S}_s=\mathcal{S}_{p_i}$, a contradiction. If $i\leqslant\ell-2$, the next vertex on the path strictly precedes $t_s$ in the order from $p_i$ (the length breaks ties of weight), and its direct edge from $p_i$ is essential. The certification property follows from $I_r$(\ref{inv:certified}).
\end{proof}

\begin{lemma}[Lists $\ds{C}$]\label{lem:Clist}
Suppose the canonical path $\pi(s,t)$ has at least two edges, its first edge is $(s,u)$, and its penultimate vertex is $y\in \mathcal{S}_s$. Then $s\in \ds{C}[y,u]$.
\end{lemma}
\begin{proof}
Since $y\ne s$ and $\pi(s,y)$ starts with $(s,u)$ by subpath closure, the assertion follows from $I_r$(\ref{inv:canonical}) and the definition of $\ds{C}$.
\end{proof}

\begin{lemma}[Fixed-point propagation]\label{lem:fp}
Let $t\coloneqq t_s$, $\pi(s,t)=\langle p_0,\ldots,p_\ell\rangle$, and $y\coloneqq p_{\ell-1}$. At any fixed point of \algname{Additional} after the certified scans, if $t\in \mathcal{S}_y$ or $\Top(\ds{H}[y])=\pk(y,t)$, then for every $i$ either $t\in \mathcal{S}_{p_i}$ or $\Top(\ds{H}[p_i])=\pk(p_i,t)$. In particular $\Top(\ds{H}[s])=\pk(s,t)$.
\end{lemma}
\begin{proof}
At such a point in the round, the assertion holds for $i=\ell$ and $i=\ell-1$. We proceed backwards, taking $i\leqslant\ell-2$ with $t\notin \mathcal{S}_{p_i}$ and putting $u\coloneqq p_{i+1}$. By Lemma~\ref{lem:B}, $t$ is next from $p_i$ and $(p_i,u)$ is certified. Moreover, $y$ strictly precedes $t$ in the order from $p_i$, hence $y\in \mathcal{S}_{p_i}$. We must show that $\algname{Submit}(p_i,y,t)$ has occurred. Its key is exact by subpath closure, since $y$ is settled from $p_i$. If the guard accepts it, it becomes the top; otherwise Lemma~\ref{lem:term} forces the existing top to be equal to it. In either case the exact key remains on top for the rest of \algname{Report}.

If $t\in \mathcal{S}_u$, the scan of $(p_i,u)$ reads $t$ as the first entry of $\ds{L}[u]$ outside $\mathcal{S}_{p_i}$, by Lemma~\ref{lem:rank}; its canonical predecessor is $y$. Otherwise the induction hypothesis gives $\Top(\ds{H}[u])=\pk(u,t)$ at the fixed point. If this top was present when $(p_i,u)$ was scanned, $\ds{L}[u]$ was exhausted (the settled sets coincide), so the scan submitted its last edge. If not, the top became exact by a subsequent push, since it can only decrease. That push put $u$ in $\ds{Q}$ unless already pending; before the fixed point $u$ was therefore popped with the exact top. By Lemma~\ref{lem:Clist}, $p_i\in \ds{C}[y,u]$, so that pop submitted $(y,t)$ to $p_i$. This covers keys already stored at the beginning of a round as well as newly generated ones.
\end{proof}

\begin{theorem}[Correctness]\label{thm:correct}
At the end of \algname{Report}, $\Top(\ds{H}[s])=\pk(s,t_s)$ for every source with a next vertex; all other stacks are empty. After \algname{Run}, $I_{r+1}$ holds. The output is the canonical predecessor matrix and exactly $\Ess$.
\end{theorem}
\begin{proof}
Fix $s,t\coloneqq t_s$ and the penultimate vertex $y$ of $\pi(s,t)$. If $t\in \mathcal{S}_y$, the claim follows from Lemma~\ref{lem:fp} after the certified phase. Otherwise Lemma~\ref{lem:B} (including its assertion for the penultimate vertex) gives $t_y=t$; by subpath closure $\pi(y,t)=(y,t)$, so $c_y=(y,t)$ by Lemma~\ref{lem:A}. When this candidate is processed, \algname{Submit} constructs the exact key and either pushes it or finds the top already exact. The ensuing fixed point gives the claim by Lemma~\ref{lem:fp}. If no next vertex exists the stack is empty by Lemma~\ref{lem:term}.

\algname{Settle} stores the exact key, its canonical predecessor and the first successor of its settled prefix (or its own head for a single edge). Subpath closure ensures these data are canonical. It appends precisely the newly required entry to $\ds{C}$ and certifies $(s,t)$ exactly if $\pi(s,t)=(s,t)$. Popping the top removes the unique entry with that destination; the remaining entries still have settled prefixes and unsettled destinations. Thus $I_{r+1}$ holds. Induction over $n-1$ rounds proves the result.
\end{proof}

The correctness argument requires only that each direct candidate be submitted and that propagation reach a fixed point after each submission. The order of the seeds enters the complexity analysis: it ensures that every pushed entry has an essential last edge.

\subsection{Running time and space}\label{sec:time}
A push may initiate further submissions through the lists $\ds{C}$. A bound on the number of seeds alone is therefore insufficient. We first prove that a non-essential last edge never enters a stack, then charge the entire propagation cost to distinct source--edge pairs.
\begin{lemma}[Order of the seed phase]\label{lem:C-order}
Let $c_x=(x,t_0)$ exist. If $c_x\ne\pi(x,t_x)$, then when $c_x$ is submitted, $\Top(\ds{H}[x])=\pk(x,t_x)$ and $c_x$ cannot cause a push.
\end{lemma}
\begin{proof}
First, $\dist(x,t_x)<w(x,t_0)$. Indeed, 
\[
\vk(x,t_x)\leqslant\vk(x,t_0)\leqslant((w(x,t_0),1),t_0).
\]
Equality of the weights would force $\hop(x,t_x)=1$, hence $c_x=\pi(x,t_x)$ by Lemma~\ref{lem:A}, a contradiction. Let $(y,t_x)$ be the last edge of $\pi(x,t_x)$, which has at least two edges (otherwise Lemma~\ref{lem:A} applies). Non-negativity gives 
\[
w(y,t_x)\leqslant\dist(x,t_x)<w(x,t_0).
\]
If $t_x\in \mathcal{S}_y$, the fixed point after the certified scans already yields the exact top at $x$. Otherwise $t_y=t_x$ and $c_y=(y,t_x)$; it is processed strictly earlier by weight and its fixed point yields the exact top at $x$. The top remains exact throughout \algname{Report}, and the candidate from $c_x$ has strictly larger weight.
\end{proof}
\begin{lemma}[Only essential entries are pushed]\label{lem:D}
In the ordered algorithm every pushed entry has an essential last edge and represents a walk entirely in $G^*$. A non-essential edge may be read or compared in the seed phase but cannot cause a push or a notification.
\end{lemma}
\begin{proof}
We argue by induction on the operations. A submission from a settled report uses the last edge of a canonical path. A submission from a stack top uses an essential last edge by the induction hypothesis. For a direct seed, Lemma~\ref{lem:C-order} implies that a push is possible only for the actual canonical single-edge path to the next vertex. All prefixes of submitted entries are settled canonical paths.
\end{proof}

\begin{theorem}\label{thm:time}
For non-negative weights, \EPRR{} uses $\mathcal{O}(n^2+nm^*+m\log(m+1))$ time and $\mathcal{O}(n^2+m)$ space, in the path-comparison model and in the comparison--addition model.
\end{theorem}
\begin{proof}
Sorting costs $\mathcal{O}(m\log(m+1))$ and initialisation costs $\mathcal{O}(n^2+m)$. Certified scans cost $\mathcal{O}(n^2+nm^*)$: each round scans at most $m^*$ edges and iterates over $n$ sources; each certified pointer advances at most $n$ times. The direct pointers advance at most $m$ times altogether. The global ranks are integers in $[0,m-1]$; for $m>0$ a two-pass radix sort with base $n$ (for $n\geqslant2$) orders the at most $n$ seeds in $\mathcal{O}(n)$ per round (there is nothing to sort when $m=0$). Seed comparisons and empty \algname{Additional} calls cost $\mathcal{O}(n^2)$.

Fix a source $u$ and a destination $t$. Entries for $t$ strictly decrease over their entire lifetime: if an entry is replaced, the new one is smaller than the current top, hence smaller than the old entry, and if it is popped, $t$ is settled forever. Once a key $\ck(u,e)$ can be submitted, its prefix is settled and never changes. If it were pushed twice, the second push would contradict the strict decrease of entries for its destination. By Lemma~\ref{lem:D}, there are at most $nm^*$ pushes. Each pop of $u$ from $\ds{Q}$ is charged to the most recent push in $\ds{H}[u]$ since its preceding pop (or since the start of \algname{Report}). By Lemma~\ref{lem:term} the top changes only by a push during \algname{Report}. The most recent push is therefore the key actually reported, and no push is charged twice. Write $\ds{C}_{\mathrm{fin}}[x,u]$ for the final list. Each pop with last edge $(x,t)$ costs $\mathcal{O}(1+|\ds{C}_{\mathrm{fin}}[x,u]|)$, and
\[
\sum_{(x,t)\in \Ess}\sum_{u\in \mathcal{V}}(1+|\ds{C}_{\mathrm{fin}}[x,u]|)\leqslant (2n-1)m^*,
\]
since for a fixed $x$ each source different from $x$ belongs to at most one list. This bounds all \algname{Additional} work, including failed submissions. \algname{Run} costs $\mathcal{O}(n^2)$ over all rounds.

The output, settled data, membership indicators, stack handles and lists $\ds{C}$ take $\mathcal{O}(n^2)$ space; the edge lists and pointers take $\mathcal{O}(m)$. There are at most $n^2$ stack entries. Each path representation stores a reference to its settled canonical prefix, together with the last edge and the length of the represented path. Settled paths never change; discarded candidates have no remaining references after the current operation and can be freed. Thus even symbolic representations require only $\mathcal{O}(n^2+m)$ space. All key comparisons use a single path-weight comparison and constant-time comparisons of lengths and identifiers; no weight arithmetic is required in the path-comparison model.
\end{proof}

\subsection{Quadratic regimes}\label{sec:regimes}
Since $m\log(m+1)=\mathcal{O}(nm)$ and $m\log(m+1)=\mathcal{O}(n^2\log n)$ for simple graphs with $n\geqslant2$, the bound is never asymptotically worse than those of \PRR{} and \algname{Hidden Paths}. As a bound it is of strictly smaller asymptotic order than $n^2+nm$ when $m=\omega(n)$ and $m^*=o(m)$, and than $nm^*+n^2\log n$ when $m=o(n^2)$ and $m^*=o(n\log n)$. The latter comparison also applies to the stated heap-based bounds of \algname{short} and \algname{branchchecking} when $m_0=m^*$ and their weight assumptions hold; for positive weights, Theorem~\ref{thm:strict} below gives the comparison on all instances.

\begin{corollary}\label{cor:quadratic}
If $m=\mathcal{O}(n^2/\log n)$ and $m^*=\mathcal{O}(n)$, \EPRR{} runs in $\mathcal{O}(n^2)$ time, which is optimal.
\end{corollary}

The following families illustrate how the density of a graph may vary independently of the size of its essential subgraph.

\begin{definition}[ChainFan families]\label{def:chainfan}
Let $k\geqslant1$ be an integer and $\alpha\in[0,1]$. Set
\[
\mathcal{V}\coloneqq\{c_0,\ldots,c_k,t_1,\ldots,t_k\},
\qquad n\coloneqq 2k+1,
\qquad q\coloneqq\min\{k,\lceil n^\alpha\rceil\}.
\]
Fix real weights $w_0>k+1$ and $w_1>w_0+k$. The family $\mathrm{ChainFan}_{k,\alpha}$ consists of the digraphs on $\mathcal{V}$ with the following edges:
\begin{itemize}
\item chain edges $(c_i,c_{i+1})$ of weight $1$, for $0\leqslant i<k$;
\item terminal fan edges $(c_k,t_j)$ of weight $1$, for $1\leqslant j\leqslant k$;
\item for each $0\leqslant i<k$, exactly $q$ edges $(c_i,t_j)$ to distinct terminal vertices, with weights in $[w_0,w_0+k)$ (the heavy edges).
\end{itemize}
The family $\mathrm{StrongChainFan}_{k,\alpha}$ is obtained by adding to each such graph the return edges $(t_j,c_0)$ of weight $w_1$, for $1\leqslant j\leqslant k$.
\end{definition}

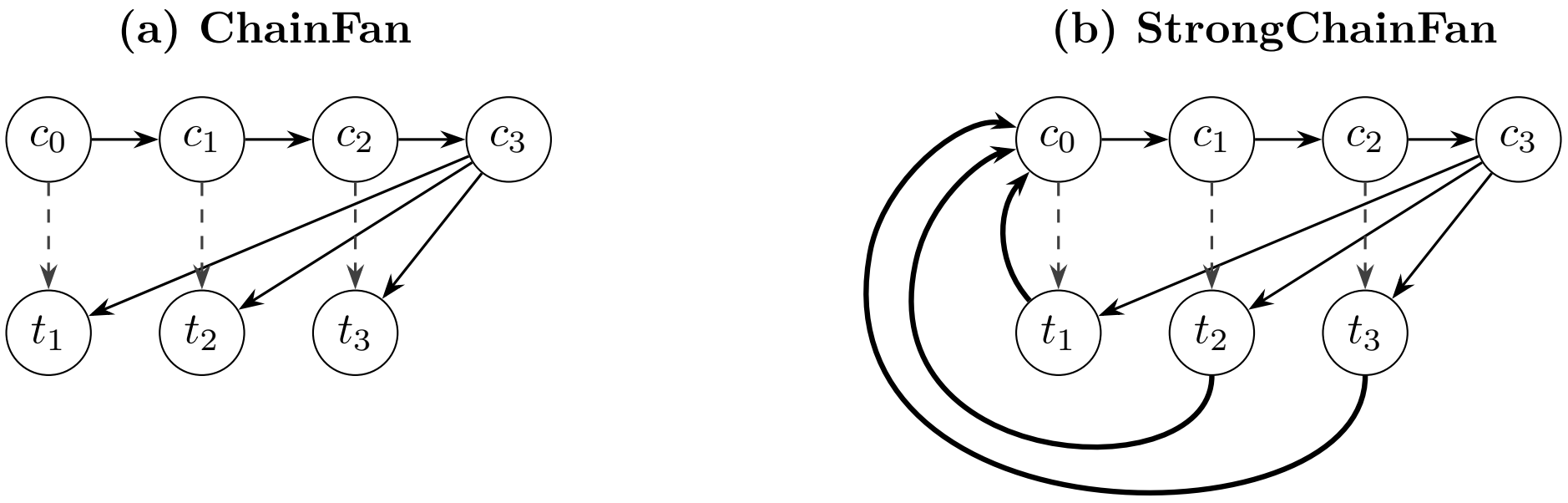
\begin{figure}[!htbp]
\centering
\begin{tikzpicture}[x=0.9cm,y=0.9cm]
\foreach \offset/\strong in {0/0,8.0/1}{
  \begin{scope}[xshift=\offset cm]
  \foreach \i in {0,1,2,3}{\node[graphvertex] (c\i) at ({1.35*\i},1.6) {$c_\i$};}
  \foreach \j in {1,2,3}{\node[graphvertex] (t\j) at ({1.35*(\j-1)},-0.1) {$t_\j$};}
  \foreach \i/\j in {0/1,1/2,2/3}{\draw[grapharc] (c\i) -- (c\j);}
  \foreach \j in {1,2,3}{\draw[grapharc] (c3) -- (t\j);}
  \foreach \i/\j in {0/1,1/2,2/3}{\draw[graphheavy] (c\i) -- (t\j);}
  \ifnum\strong=1
    \draw[graphfocus] (t1) to[bend left=42] (c0);
    \draw[graphfocus] (t2) .. controls (1.35,-1.5) and (-1.7,-1.35) .. (-1.25,0.55) .. controls (-1.12,1.1) and (-0.65,1.45) .. (c0);
    \draw[graphfocus] (t3) .. controls (2.7,-2.0) and (-2.2,-2.0) .. (-1.65,0.65) .. controls (-1.5,1.3) and (-0.8,1.83) .. (c0);
    \node[graphpanel] at (1.9,2.55) {(b) StrongChainFan};
  \else
    \node[graphpanel] at (1.9,2.55) {(a) ChainFan};
  \fi
  \end{scope}
}
\end{tikzpicture}
\caption{The ChainFan families for $k=3$ and $q=1$. Thin solid edges have weight $1$; dashed heavy edges have weights in $[w_0,w_0+k)$. Panel (b) adds the thick return edges of weight $w_1$. All solid edges are strictly essential; all dashed edges are non-essential.}
\label{fig:chainfan}
\end{figure}

Figure~\ref{fig:chainfan} shows a small instance of each family.

\begin{proposition}[Structure and density of ChainFan families]\label{prop:chainfan}
The graphs in $\mathrm{ChainFan}_{k,\alpha}$ are acyclic, and those in $\mathrm{StrongChainFan}_{k,\alpha}$ are strongly connected. In both families all edges except the heavy edges are strictly essential, and
\[
\begin{array}{c|cc}
 & m & m^*\\
\hline
\mathrm{ChainFan}_{k,\alpha} & 2k+kq & 2k\\
\mathrm{StrongChainFan}_{k,\alpha} & 3k+kq & 3k
\end{array}.
\]
In particular, for fixed $\alpha\in[0,1]$, both families satisfy $m=\Theta(n^{1+\alpha})$ and $m^*=\Theta(n)$.
\end{proposition}
\begin{proof}
The ordering $c_0,\ldots,c_k,t_1,\ldots,t_k$ is topological for the acyclic family. In the strongly connected family every vertex can reach $c_0$, and $c_0$ can reach every vertex. Each chain or terminal fan edge has weight $1$, whereas any alternative path has at least two edges of weight at least $1$. Each return edge is the only outgoing edge of its tail and hence is the unique shortest path between its endpoints. For every heavy edge $(c_i,t_j)$, the path $c_i\to c_{i+1}\to\cdots\to c_k\to t_j$ has weight $k-i+1\leqslant k+1<w_0\leqslant w(c_i,t_j)$. Thus precisely the heavy edges are non-essential. Counting the edges gives the displayed values, and $q=\Theta(n^\alpha)$ for fixed $\alpha\in[0,1]$.
\end{proof}

\paragraph{Algorithmic consequences.}
For fixed $0<\alpha<1$, on $\mathrm{StrongChainFan}_{k,\alpha}$, \PRR{} scans every edge in each of its $n-1$ rounds and takes $\Theta(n^{2+\alpha})$ time, whereas \algname{Hidden Paths} has the bound $\mathcal{O}(n^2\log n)$ and \EPRR{} takes $\mathcal{O}(n^2)$ time by Corollary~\ref{cor:quadratic}. The latter two bounds also hold on $\mathrm{ChainFan}_{k,\alpha}$. At $\alpha=0$, both families have only $\mathcal{O}(n)$ edges and the three algorithms have bounds $\mathcal{O}(n^2)$ for \PRR{} and \EPRR{}, and $\mathcal{O}(n^2\log n)$ for \algname{Hidden Paths}. At $\alpha=1$, all fan edges are present: $m=k^2+2k$ in the acyclic family and $m=k^2+3k$ in the strongly connected family. On these dense families \PRR{} scans $\Theta(n^3)$ edges, whereas the bound of Theorem~\ref{thm:time} is $\mathcal{O}(n^2\log n)$. A single hub $c_k$ suffices for the preprocessing of Proposition~\ref{prop:hub}, giving quadratic time on both dense families.

\section{The seed order}
\subsection{Adverse seed orders}\label{sec:trap}
Duin~\cite[Section~2.2, Figure~5]{Dui07} already illustrates how increasing-weight scans avoid unnecessary label improvements and expedite arc elimination. The following family establishes a quantitative separation for the particular guarded-seed mechanism of \EPRR{}: an adverse order generates cubically many non-essential pushes despite a sparse essential subgraph.
For $k\geqslant 1$ let $\mathrm{Trap}_k$ consist of a zero-weight directed cycle $x_0\to\cdots\to x_{k-1}\to y\to x_0$, the edges $y\to a_j$ of weight $bj$ and $a_j\to t_j$ of weight $1$ for $1\leqslant j\leqslant k$, and the dominated edges $x_i\to t_j$ of weight $bj+2+k-i$ for $0\leqslant i<k$, where $b\coloneqq k+4$. Thus $n=3k+1$, $m=k^2+3k+1$ and $m^*=3k+1$. The last assertion follows because the cycle and the two-edge branches have no cheaper alternative, while every heavy edge is dominated by the zero-cycle path to $y$ followed by its branch.

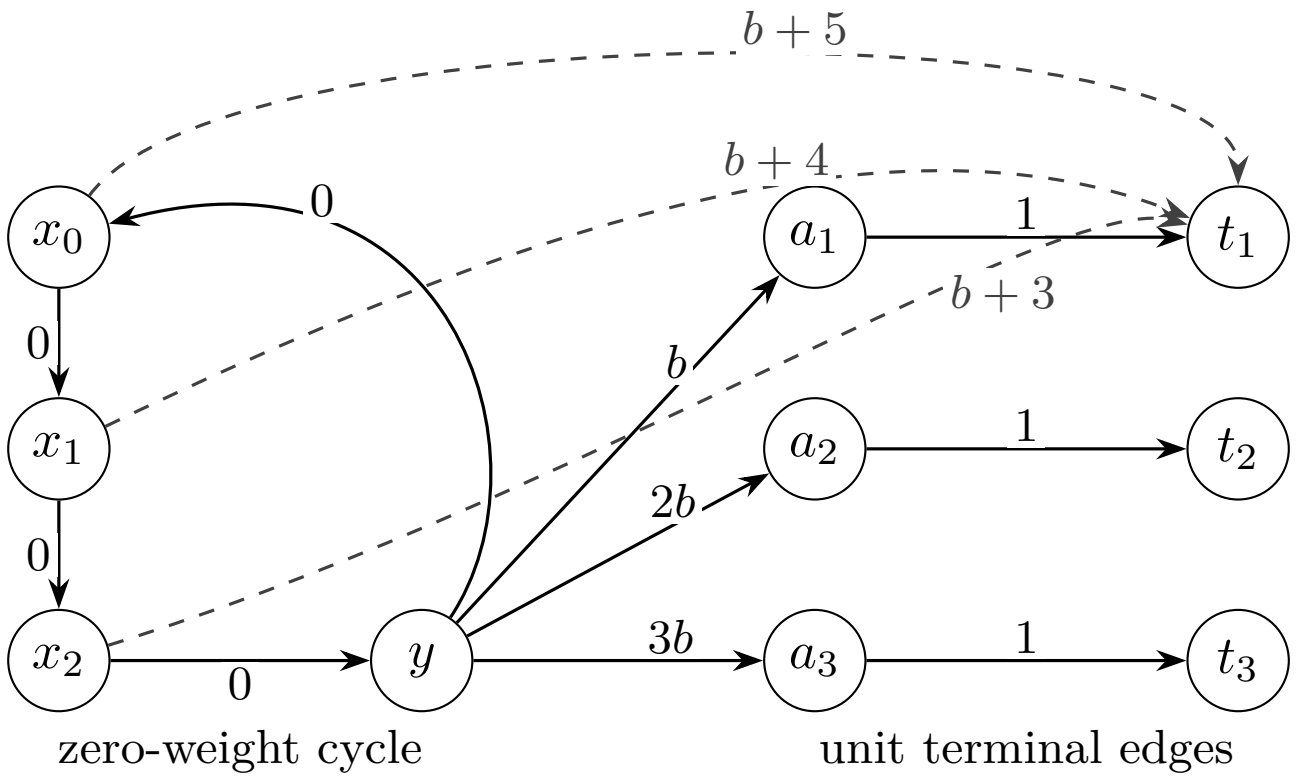
\begin{figure}[!htbp]
\centering
\begin{tikzpicture}[x=1cm,y=1cm]
  \node[graphvertex] (x0) at (0,2.1) {$x_0$};
  \node[graphvertex] (x1) at (0,0.7) {$x_1$};
  \node[graphvertex] (x2) at (0,-0.7) {$x_2$};
  \node[graphvertex] (y) at (2.4,-0.7) {$y$};
  \draw[grapharc] (x0) -- node[graphlabel,left] {$0$} (x1);
  \draw[grapharc] (x1) -- node[graphlabel,left] {$0$} (x2);
  \draw[grapharc] (x2) -- node[graphlabel,below] {$0$} (y);
  \draw[grapharc] (y) .. controls (3.3,0.65) and (2.6,2.8) .. node[graphlabel,near end,above] {$0$} (x0);
  \foreach \j/\yy/\ww in {1/2.1/b,2/0.7/2b,3/-0.7/3b}{
    \node[graphvertex] (a\j) at (5.0,\yy) {$a_\j$};
    \node[graphvertex] (t\j) at (7.8,\yy) {$t_\j$};
    \draw[grapharc] (a\j) -- node[graphlabel,above] {$1$} (t\j);
    \draw[grapharc] (y) -- node[graphlabel,pos=.68,above] {$\ww$} (a\j);
  }
  \draw[graphheavy] (x0) .. controls (1.1,3.6) and (7.8,3.6) .. node[graphlabel,pos=.55,above] {$b+5$} (t1);
  \draw[graphheavy] (x1) .. controls (2.7,2.0) and (5.4,3.05) .. node[graphlabel,pos=.60,above] {$b+4$} (t1);
  \draw[graphheavy] (x2) .. controls (3.4,0.35) and (6.6,2.4) .. node[graphlabel,pos=.72,below] {$b+3$} (t1);
  \node[font=\footnotesize,align=center] at (1.2,-1.3) {zero-weight cycle};
  \node[font=\footnotesize,align=center] at (6.4,-1.3) {unit terminal edges};
\end{tikzpicture}
\caption{The family $\mathrm{Trap}_k$ for $k=3$ ($b=k+4$). Solid edges are essential. Only the dashed heavy edges with destination $t_1$ are drawn; the analogous edges to $t_2,t_3$ are omitted. For the seed order $x_0,x_1,x_2,y$, the successive heavy candidates to $t_1$ have decreasing weight, before the lighter seed $(y,a_1)$ of weight $b$ is processed.}
\label{fig:trap}
\end{figure}

Figure~\ref{fig:trap} displays the cycle and the branches, highlighting the heavy candidates for a single destination.

\begin{proposition}[Adverse seed order]\label{prop:trap}
Keep \algname{Submit}, immutable entries and the fixed point after every seed, but process the seeds of $x_0,\ldots,x_{k-1},y$ in this order (other sources may follow). On $\mathrm{Trap}_k$ the algorithm remains correct but performs exactly $k^2(k+1)=\Theta(n^3)$ pushes with non-essential last edges.
\end{proposition}
\begin{proof}
All cycle sources first settle all cycle vertices: zero-weight paths take priority over every positive path. In the first round, the seed of each cycle source is its zero-weight outgoing edge. Once these edges are certified, the next cycle vertex is identified by the certified phase (the last edge of its path is already settled from its own tail after round one), so no positive seed can push while any zero vertex remains. Reports from the certified cycle edges concern only zero vertices during these rounds: their lists contain only zero vertices, and any report of a stack top originates in a zero seed. In particular at the start of the first positive round all cycle stacks are empty.

We induct on $j$. At the start of the round for $a_j$, the settled sets of cycle sources are the cycle together with $a_l,t_l$ for $l<j$, and their stacks are empty. The certified outgoing edges of cycle sources are cycle edges and, at $y$, edges to earlier $a_l$. The certified phase cannot introduce a new positive candidate: the cycle lists are identical as sets, and the lists of earlier $a_l$ contain only $a_l,t_l$, both settled from $y$. The direct candidates are $(x_i,t_j)$ and $(y,a_j)$; $b>k+2$ separates all weights of successive branches.

When $(x_i,t_j)$ is submitted, its weight is less than that of the preceding heavy seed if any. For every cycle source $v$, the settled path to $x_i$ has weight zero. The lists $\ds{C}[x_i,u]$ contain the children in the entire canonical tree to $x_i$ on the cycle, a directed chain rooted at $x_i$. The heavy seed propagates along the whole chain: at each vertex its weight beats the current top (empty for the first seed, otherwise of the preceding larger weight). It replaces the existing entry for $t_j$ if present. No other seed is processed before this fixed point. Each of the $k$ heavy seeds thus causes $k+1$ pushes. The seed $(y,a_j)$, of smaller weight, then propagates the exact next candidate $a_j$ to every cycle source and all settle it. Their only remaining stack entry is the heavy candidate for $t_j$ of weight $bj+3$.

In the next round, $y\to a_j$ is certified, and the canonical last edge $a_j\to t_j$ becomes available through the certified scan of this edge: $a_j$ has already settled $t_j$ in its first round. This yields the exact key at $y$, and the fixed-point lemma gives the exact key for every cycle source. It replaces the heavy candidate and blocks all heavy seeds. All cycle sources settle $t_j$ and their stacks are again empty. Other sources have no path back into the cycle, and cannot introduce a different report to these sources via any certified edge.

There are exactly $k^2(k+1)$ non-essential pushes: the induction excludes such pushes in the zero-weight rounds and the rounds for $t_j$, and sources outside the cycle cannot reach a heavy edge. Moreover, the uniqueness-of-push and list-scan arguments of Theorem~\ref{thm:time} remain valid when $\Ess$ is replaced by $\mathcal{E}$ (only the essentiality lemma is lost); the upper bound is $\mathcal{O}(n^2+nm+m\log(m+1))=\mathcal{O}(n^3)$. \end{proof}
An arbitrary order may therefore invalidate the parameterised bound; the example does not establish that increasing-weight order is the only admissible order.

\subsection{Selection of direct candidates}\label{sec:selection}
The proof of Lemma~\ref{lem:C-order} uses the global order only to ensure that a seed capable of producing a smaller exact top is processed before a heavier seed. At a fixed point, a candidate that fails the guard can be omitted. This permits the use of selection in place of the global seed order, while retaining the local order of each outgoing list.

\begin{theorem}[Selection]\label{thm:sel}
Instead of the ordered seed loop, repeatedly choose a seed whose key is strictly smaller than its source's top, minimising $(w,\mathrm{head},\mathrm{tail})$ among these seeds. \algname{Submit} it and run \algname{Additional} to a fixed point; stop when none qualifies. Each selected seed is the actual canonical single-edge path to the next vertex of its source. Correctness and the essentiality lemma hold, and this phase costs $\mathcal{O}(n^2+nm^*)$ in total.
\end{theorem}
\begin{proof}
At a fixed point, a seed failing the guard can never qualify later in the round since tops decrease. Suppose a selected seed $(x,t_0)$ is not the next canonical path. As in the proof of Lemma~\ref{lem:C-order}, the last edge $(y,t_x)$ of $\pi(x,t_x)$ has strictly smaller weight, and either $t_x\in \mathcal{S}_y$ or it is $c_y$. In the first case, or if the top of $y$ is exact, Lemma~\ref{lem:fp} implies that the selected seed cannot qualify. Otherwise $c_y$ qualifies and has smaller weight, contradicting selection. Hence the seed selected is exact and is certified at \algname{Run}; it cannot be selected in a later round. There are at most $m^*$ selections and at most $n-1$ final unsuccessful scans, each costing $\mathcal{O}(n)$. When selection terminates, all true single-edge seeds have exact tops (otherwise they would qualify), so the proof of Theorem~\ref{thm:correct} applies.
\end{proof}

\begin{corollary}\label{cor:selection}
With separately sorted out-lists, the running time is 
\[
\mathcal{O}(n^2+nm^*+m+\sum_x \deg^+(x)\log(\deg^+(x)+1)).
\]
If the lists are supplied sorted, it is $\mathcal{O}(n^2+nm^*+m)$.
\end{corollary}
The corollary includes the cost of reading the input. Instead of sorting, one may build a binary min-heap of outgoing edges for each source in linear total time, removing an edge from the top only when its head is already settled. With $p_{\mathrm{exp}}$ such expired extractions in total and maximum out-degree $\Delta^+$, the time becomes $\mathcal{O}(n^2+nm^*+m+p_{\mathrm{exp}}\log(\Delta^++1))$. This is an instance-dependent bound, not a general removal of the logarithmic factor; in particular $p_{\mathrm{exp}}$ can be large. The heaps are used only for the direct seeds, not for the tentative path computations.

\section{Strictly essential edges and zero weights}\label{sec:strict}
The minimum-hop rule of Section~\ref{sec:prelim} favours a direct edge over any equally light indirect path. To restrict propagation to strictly essential edges, it is natural to reverse this preference. Simply negating the hop count, however, makes a zero-weight edge lexicographically negative, which invalidates the settlement argument. A potential on the zero-weight subgraph restores positivity without changing the order of paths between fixed endpoints.

Let $\mathcal{E}_0$ be the set of edges of weight zero and $G_0\coloneqq (\mathcal{V},\mathcal{E}_0)$; for positive weights $\mathcal{E}_0=\emptyset$.

\subsection{Lexicographic potentials}
First assume that $G_0$ is acyclic. Let 
\[
r\colon \mathcal{V}\to\{0,\ldots,n-1\}
\]
be a topological numbering of $G_0$ and put $p(v)\coloneqq 2r(v)$. Define
\[
\LexWeight(u,v)\coloneqq \bigl(w(u,v),\,p(v)-p(u)-1\bigr),
\]
with values in $\mathbb{R}\times\mathbb{Z}$ ordered lexicographically. Every $\LexWeight(u,v)$ is strictly positive:
\begin{itemize}
\item if $w(u,v)>0$, by its first coordinate;
\item if $w(u,v)=0$, then $(u,v)\in \mathcal{E}_0$ and $r(v)>r(u)$, so the second coordinate is at least $1$.
\end{itemize}
For a walk $\rho$ from $s$ to $t$, the sum telescopes: 
\[
\LexWeight(\rho)=\bigl(w(\rho),\,p(t)-p(s)-|\rho|\bigr).
\]
Every nonempty closed walk has strictly positive transformed weight, so shortest walks are simple paths. Since $p(t)-p(s)$ depends only on the endpoints, minimising $\LexWeight$ means minimising the weight and, among shortest paths, maximising the number of edges.

The \emph{maximum-hop canonical path} $\MaxPi(s,v)$ is the shortest path that is lexicographically minimum in weight, negated number of edges and reversed vertex sequence. It does not depend on the choice of $r$. Write 
\[
\MaxLd(s,v)\coloneqq \LexWeight(\MaxPi(s,v))
\quad\text{and}\quad 
\MaxVk(s,v)\coloneqq (\MaxLd(s,v),v);
\]
for $v\ne s$ and $v\in \mathcal{R}(s)$ let 
\[
\MaxPk(s,v)\coloneqq (\MaxLd(s,v),v,x),
\]
where $x$ is the predecessor of $v$ on $\MaxPi(s,v)$. The keys of Section~\ref{sec:algo} are formed with $\LexWeight$ in place of $(w,1)$. Define $\MaxRank_s(t)$ as in Section~\ref{sec:prelim}, using $\MaxVk$ in place of $\vk$; the convention of infinite keys for unreachable vertices is unchanged.

The maximum-hop rule has a structural antecedent in Robert~\cite{Rob71}, who works with Q-semirings under his hypotheses (H) and (C), both satisfied by the non-negative min-plus semiring. His proof of Theorem~3.5 shows that, in the absence of cycles of weight equal to the multiplicative identity (zero in our setting), a shortest path of maximal edge count between distinct vertices consists entirely of strictly essential arcs. In particular, the strictly essential arcs form the unique inclusion-minimal subgraph preserving all distances (cf.~\cite[Corollary~3.6]{Rob71}; our diagonal distances are zero by the empty-walk convention). Robert's algorithm uses a generalised Warshall recurrence and Boolean essential-arc indicators~\cite[Theorem~4.1 and Corollary~4.2]{Rob71}, with a cubic number of semiring operations; his example in Section~5, Case~2, shows why this procedure cannot be applied unchanged when a zero-weight cycle exists. A related tie-break is in~\cite[Definition~1]{Dui05}: among shortest paths with the same endpoints, Duin prefers any path of several edges to a single arc. The following theorem implements the maximal-length principle within the synchronous reporting scheme by means of the lexicographic weights $\LexWeight$.

\begin{theorem}[Strictly essential edges]\label{thm:strict}
Let the weights be non-negative and let the zero-weight edges form an acyclic subgraph; in particular, let all weights be positive. Run \EPRR{}, with the ordered or the selection seed phase, using $\LexWeight$: candidate entries are 
\[
(\ds{D}[s,x]+\LexWeight(x,t),t,x),
\]
and seeds are ordered by $(\LexWeight,\mathrm{head},\mathrm{tail})$. Then:
\begin{enumerate}
\item the output is the maximum-hop canonical predecessor matrix;
\item the certified edges are exactly $\StrictEss$, the edges that are the unique shortest path between their endpoints;
\item the running time is $\mathcal{O}(n^2+nm_0+m\log(m+1))$ and the space is $\mathcal{O}(n^2+m)$, where 
\[
m_0\coloneqq |\StrictEss|\leqslant m^*.
\]
\end{enumerate}
The zero-weight edges are recognised with $m$ comparisons against the empty walk, and $r$ is computed in $\mathcal{O}(n+m)$ time. Comparing two values of $\LexWeight$ costs one path comparison, followed if necessary by integer arithmetic on stored endpoints and lengths.
\end{theorem}
\begin{proof}
The ambient group $\mathbb{R}\times\mathbb{Z}$ with componentwise addition and lexicographic order is a totally ordered abelian group, and every edge has strictly positive value. Additivity, the triangle inequality and the order compatibility used in Sections~\ref{sec:prelim}--\ref{sec:time} therefore hold for $\LexWeight$, with $\MaxLd$ in place of $\ld$. Two different paths with the same endpoints and the same value of $\LexWeight$ have the same weight and the same number of edges; their tie is broken by the reversed vertex sequence and the predecessor identifier, as before.

We examine the changes to the arguments that depend on the tie-break.
\begin{itemize}
\item \emph{Subpath closure} (Lemma~\ref{lem:subpath}). Replacing a noncanonical subpath improves the key. If a vertex repeats, removing the closed subwalk strictly decreases the transformed weight.
\item \emph{Characterisation of essential edges.} Any other shortest $x$--$t$ path has at least two edges and hence a strictly smaller value of $\LexWeight$. So 
\[
\MaxPi(x,t)=(x,t)
\]
exactly when $(x,t)$ is the unique shortest path, and the essential edges of the modified rule are $\StrictEss$. By subpath closure, every edge of a maximum-hop canonical path lies in $\StrictEss$.
\item \emph{Rank monotonicity} (Lemma~\ref{lem:rank}). The same proof applies to $\MaxLd$. Moreover,
\[
\MaxRank_t(t)=1,
\]
since every nonempty path has positive transformed weight.
\item \emph{Lemma~\ref{lem:A}.} The direct edge is a path, so 
\[
\MaxVk(x,v)\leqslant(\LexWeight(x,v),v).
\]
The out-lists are sorted by $(\LexWeight,\mathrm{head})$, so the original chain of inequalities applies.
\item \emph{Lemmas~\ref{lem:B} and~\ref{lem:fp}.} The next vertex on a canonical path strictly precedes its endpoint, by positivity of $\LexWeight$.
\item \emph{Lemma~\ref{lem:C-order}.} The path $\MaxPi(x,t_x)$ has at least two edges, by Lemma~\ref{lem:A}. Positivity gives 
\[
\LexWeight(y,t_x)<\MaxLd(x,t_x)\leqslant\LexWeight(x,t_0).
\]
If $t_x\in \mathcal{S}_y$, Lemma~\ref{lem:fp} already gives the exact top after the certified scans. Otherwise $c_y=(y,t_x)$ by Lemmas~\ref{lem:B} and~\ref{lem:A}, so it is processed strictly earlier in the order of seeds and the ensuing fixed point gives the exact top at $x$. Moreover $\MaxPk(x,t_x)$ is strictly smaller than the key $(\LexWeight(x,t_0),t_0,x)$ of the direct candidate:
\begin{itemize}
\item if $t_0\ne t_x$, this follows from the choice of $t_x$;
\item if $t_0=t_x$, the canonical path either has smaller original weight or has equal original weight and more edges than the direct edge. In both cases 
\[
\MaxLd(x,t_x)<\LexWeight(x,t_0).
\]
\end{itemize}
Hence the direct candidate cannot be pushed.
\item \emph{Theorem~\ref{thm:sel}.} Its proof uses only the strict inequality of the previous item.
\end{itemize}
Lemmas~\ref{lem:term}, \ref{lem:Clist} and~\ref{lem:D}, Theorem~\ref{thm:correct} and the charging argument of Theorem~\ref{thm:time} do not depend on the tie-break. With the strictly essential edges they give at most $nm_0$ pushes and $\mathcal{O}(n^2+nm_0)$ propagation work.
\end{proof}

\begin{corollary}\label{cor:strict}
Under the assumptions of Theorem~\ref{thm:strict}:
\begin{enumerate}
\item with out-lists sorted by $(\LexWeight,\mathrm{head})$, the selection variant runs in $\mathcal{O}(n^2+nm_0+m)$ time;
\item if $m=\mathcal{O}(n^2/\log n)$ and $m_0=\mathcal{O}(n)$, the running time is $\mathcal{O}(n^2)$, which is optimal, even when $m^*$ is much larger than $m_0$.
\end{enumerate}
\end{corollary}
\begin{proof}
(1) Corollary~\ref{cor:selection} applies with the transformed local orders and $m_0$ in place of $m^*$. (2) Under the hypotheses $m\log(m+1)=\mathcal{O}(n^2)$; the output has size $\Theta(n^2)$.
\end{proof}

The two conventions compute the same distances but may give different canonical predecessor matrices. Theorem~\ref{thm:strict} solves APSP with the maximum-hop convention; it does not compute the canonical paths of Section~\ref{sec:prelim} faster. For positive weights its bound is never asymptotically larger than the heap-based bounds $\mathcal{O}(nm_0+n^2\log n)$ of \algname{short} and \algname{branchchecking}, ties included, because $m\log(m+1)=\mathcal{O}(n^2\log n)$. This compares guarantees, not running times on individual instances.

On the complete acyclic digraph with $w(i,j)=j-i$ of Section~\ref{sec:prelim}:
\begin{itemize}
\item the original tie-break certifies all $n(n-1)/2$ edges and performs $\Theta(n^3)$ work after sorting;
\item the maximum-hop rule certifies only the $n-1$ consecutive edges and performs $\mathcal{O}(n^2)$ work after sorting, so with sorted lists the selection variant runs in $\mathcal{O}(n^2)$ total time.
\end{itemize}
\subsection{Contraction of zero-weight components}
The strongly connected components of $G_0$ are the \emph{zero components}. Vertices in the same zero component are at distance zero from each other in both directions, so they have the same distances to and from every other vertex. Let $\QuotG$ be the simple digraph with one vertex for each zero component. For every ordered pair $(\mathcal{A},\mathcal{B})$ of distinct components joined by at least one edge, $\QuotG$ has one edge $(\mathcal{A},\mathcal{B})$; its \emph{representative} is a minimum-weight edge from $\mathcal{A}$ to $\mathcal{B}$ (ties by identifier), and it carries that weight. Write $\operatorname{comp}(v)$ for the component of $v$ and $m_0(\QuotG)$ for the number of strictly essential edges of $\QuotG$.

\begin{theorem}[Contraction of zero components]\label{thm:contract}
Let the weights be non-negative. Then 
\[
\dist_G(u,v)=\dist_{\QuotG}(\operatorname{comp}(u),\operatorname{comp}(v)),
\] 
the zero-weight edges of $\QuotG$ form an acyclic subgraph, and $m_0(\QuotG)\leqslant m^*$. In the path-comparison model one can compute in $\mathcal{O}(n^2+n\,m_0(\QuotG)+m\log(m+1))$ time and $\mathcal{O}(n^2+m)$ space:
\begin{itemize}
\item a shortest path for every reachable pair, represented by one shortest-path tree per source;
\item in the comparison--addition model, also all distances.
\end{itemize}
If $G_0$ is acyclic, then $\QuotG=G$.
\end{theorem}
\begin{proof}
\emph{Distances.} We map a walk of $G$ to $\QuotG$ by deleting the edges inside components and replacing each other edge by the edge of $\QuotG$ between the same components. The weight does not increase, since internal edges have non-negative weight and representatives are minimal. Conversely, a path of $\QuotG$ lifts to a walk of $G$ of the same weight by joining the representatives inside each component with paths of weight zero. Hence the distances coincide.

\emph{Zero-weight edges of $\QuotG$.} A cycle of such edges would join several components by zero-weight edges in both directions, contradicting maximality of the components.

\emph{The bound $m_0(\QuotG)\leqslant m^*$.} If $(\mathcal{A},\mathcal{B})$ is strictly essential in $\QuotG$, its representative $(a,b)$ satisfies 
\[
w(a,b)=\dist_{\QuotG}(\mathcal{A},\mathcal{B})=\dist_G(a,b),
\]
so it is essential in $G$. Different edges of $\QuotG$ have different representatives.

\emph{Representation of quotient walks.} For each zero component $\mathcal{A}$, we choose a root $r_{\mathcal{A}}$ and construct an in-arborescence and an out-arborescence of its zero-weight subgraph, both rooted at $r_{\mathcal{A}}$. Their union $S_{\mathcal{A}}$ is strongly connected and has at most $2(|\mathcal{A}|-1)$ edges. For each vertex $v\in \mathcal{A}$, store a reference to the zero-weight walk $\rho^{\mathrm{in}}_v$ from $v$ to $r_{\mathcal{A}}$ in the in-arborescence and to the zero-weight walk $\rho^{\mathrm{out}}_v$ from $r_{\mathcal{A}}$ to $v$ in the out-arborescence. These representations can be built in tree order by prepending or appending one edge to a previously represented walk, starting with the empty walk at $r_{\mathcal{A}}$. They use $\mathcal{O}(n)$ concatenation nodes in total and the trees are obtained in $\mathcal{O}(n+m)$ time.

For each quotient edge $(\mathcal{A},\mathcal{B})$ with representative $(a,b)$, store the walk 
\[
\rho_{\mathcal{A},\mathcal{B}}\coloneqq \rho^{\mathrm{out}}_a\circ(a,b)\circ \rho^{\mathrm{in}}_b,
\]
from $r_{\mathcal{A}}$ to $r_{\mathcal{B}}$. Its original weight equals the weight of the quotient edge. We represent the empty quotient walk at $\mathcal{A}$ by the empty walk at $r_{\mathcal{A}}$. Concatenation of quotient walks then corresponds to a single concatenation of their represented original walks: the endpoints agree at the common root. The lifted walk need not be simple, which the model permits. One original path comparison therefore suffices for the first coordinate of each quotient comparison, including comparisons against the empty walk. For the lexicographic second coordinate of Theorem~\ref{thm:strict}, maintain the quotient endpoints and number of quotient edges, not the length of the lifted walk. Each quotient edge representation uses a constant number of references, and each extension of a represented quotient path adds a constant number of nodes. The fixed zero-walk and quotient-edge representations occupy $\mathcal{O}(n+m)$ space; the additional live representations obey the same lifetime bound as in Theorem~\ref{thm:time}.

\emph{Algorithm.} Classify edges against the empty walk, compute the zero components and their trees in $\mathcal{O}(n+m)$ time, and select the representatives with $\mathcal{O}(m)$ comparisons of edges, using an array indexed by pairs of components (initialised in $\mathcal{O}(n^2)$ time). Then:
\begin{enumerate}
\item Run the algorithm of Theorem~\ref{thm:strict} on $\QuotG$, using the representations just described.
\item Retain the sparse spanning subgraphs $S_{\mathcal{A}}$ for the expansion.
\item For a source $s$ and a component $\mathcal{A}$ reachable from $\operatorname{comp}(s)$, define the entry vertex $e_{\mathcal{A}}$. If $\mathcal{A}=\operatorname{comp}(s)$, then $e_{\mathcal{A}}\coloneqq s$. Otherwise let $(\mathcal{B},\mathcal{A})$ be the last edge of the canonical path of $\QuotG$ from $\operatorname{comp}(s)$ to $\mathcal{A}$, with representative $(a,b)$; then $e_{\mathcal{A}}\coloneqq b$, with predecessor $a$.
\item The predecessors of the other vertices of $\mathcal{A}$ are their parents in a breadth-first tree of $S_{\mathcal{A}}$ from $e_{\mathcal{A}}$.
\end{enumerate}
With adjacency lists of $S_{\mathcal{A}}$ and initialisation restricted to the vertices of $\mathcal{A}$ in each search, the expansion costs $\mathcal{O}(|\mathcal{A}|)$ per pair $(s,\mathcal{A})$, hence $\mathcal{O}(n^2)$ in total. Unreachable components receive \texttt{nil} entries and the source has \texttt{nil} predecessor. For each source, the canonical paths of $\QuotG$ form a tree, and each component is entered at a single vertex, so the predecessors form a tree rooted at $s$. Every tree path alternates zero-weight paths inside components with representatives along a shortest path of $\QuotG$. Its weight is therefore $\dist_{\QuotG}(\operatorname{comp}(s),\operatorname{comp}(t))=\dist_G(s,t)$, and its vertices are distinct, because the components visited are distinct. Distances in the comparison--addition model are copied from $\QuotG$ in $\mathcal{O}(n^2)$ time. The run on $\QuotG$ costs $\mathcal{O}(n^2+n\,m_0(\QuotG)+m\log(m+1))$ by Theorem~\ref{thm:strict}.
\end{proof}

Since $m_0(\QuotG)\leqslant m^*$, the bound of Theorem~\ref{thm:contract} is at most that of Theorem~\ref{thm:time} in asymptotic order. The expanded trees need not encode the canonical paths or the essential edges of the original graph. The lower bound in Proposition~\ref{prop:zerolb} explains why the parameter of the quotient cannot simply be replaced by $m_0(G)$.

\section{Comparison lower bounds}\label{sec:lb}
Karger, Koller and Phillips~\cite[Section~3]{KKP93} already observe that their lower-bound construction can be adapted to distinct values of $m$ and $m^*$. We recall the adversary in a restricted parameter range needed for Proposition~\ref{prop:zerolb}.
\begin{proposition}\label{prop:lb}
Let $p\coloneqq \lfloor n/3\rfloor$, $2\leqslant q\leqslant p$, $m^*=2pq$ and $m^*\leqslant m\leqslant m^*+p^2$. There are $n$-vertex, $m$-edge simple digraphs with $m^*$ essential edges on which any correct deterministic path-comparison APSP algorithm needs $\Omega(nm^*)$ comparisons in the worst case.
\end{proposition}
\begin{proof}
We use the tripartite construction of~\cite[Theorems~3.3--3.4 and Corollary~3.5]{KKP93} with $p$ vertices in each outer part and $q$ in the middle, adding isolated vertices to reach $n$. Every original edge is the only path between its endpoints. The restricted adversary has $p^2(q-1)$ nonoptimal two-edge paths, each of which can be made optimal while preserving all comparisons not involving that path. Each comparison examines at most two of them, so at least $p^2(q-1)/2=\Omega(nm^*)$ comparisons are required on the base assignment. There are finitely many modified assignments. Choose $w_0$ larger than every original path weight under all of them. Add $m-m^*$ edges from the first to the last part, with distinct weights exceeding $w_0$. Each is a complete walk by itself, strictly dominated by a two-edge path. Their comparisons with original walks, with empty walks, and with one another are independent of the original adversarial assignment. Thus the original argument remains valid and exactly the original $2pq$ edges are essential.
\end{proof}
The restriction $q\geqslant2$ is necessary for this argument: for $q=1$ without padding all reachable pairs have a unique path and no weight comparison is needed. The output size separately gives a time lower bound $\Omega(n^2)$, not a comparison lower bound. Combining the two yields $\Omega(n^2+nm^*)$ time in the stated parameter range. For dense graphs with $m^*=\Theta(n)$, a logarithmic gap remains between this lower bound and our upper bound.
\begin{proposition}[Zero cycles and strictly essential edges]\label{prop:zerolb}
For every $n_0\geqslant6$ there are simple digraphs with non-negative weights, $n=3n_0$ vertices and $\Theta(n^2)$ edges, in which no edge is the unique shortest path between its endpoints ($m_0=0$), and on which every correct deterministic path-comparison APSP algorithm needs $\Omega(n^3)$ comparisons in the worst case. For these graphs $m_0(\QuotG)=\Theta(n^2)$.
\end{proposition}
\begin{proof}
We use the tripartite topology and the positive base and alternative weight assignments of the adversary in Proposition~\ref{prop:lb}, with $n_0$ vertices, $p\coloneqq \lfloor n_0/3\rfloor$ and $q\coloneqq p$ and no padding edges. All nonempty original walks have positive weight on every such assignment (the leading digits of the weights in the construction of~\cite[Section~3]{KKP93} are unchanged). Let $G$ denote an instance of this family. It is acyclic, and every edge is the only path between its endpoints, so $m_0(G)=m^*=2p^2=\Theta(n_0^2)$. The required number of comparisons is $\Omega(n_0m^*)=\Omega(n_0^3)$. Construct $G'$ as follows:
\begin{itemize}
\item replace each vertex $v$ by three copies $v_1,v_2,v_3$, joined by all six arcs of weight zero;
\item replace each edge $(u,v)$ by the nine edges $(u_i,v_j)$, all of weight $w(u,v)$.
\end{itemize}

\emph{No strictly essential edge.} An arc inside a triple has the alternative $v_i\to v_h\to v_j$ of weight zero. An edge $(u_i,v_j)$ has the alternative $u_i\to u_h\to v_j$, $h\ne i$, of the same weight. Hence $m_0(G')=0$ on every induced assignment, not just on the base assignment; the lower bound thus also applies to an algorithm given this promise.

\emph{Reduction.} Projecting every copy onto its original vertex and deleting the steps inside triples maps each walk of $G'$ to a walk of $G$ with the same weight; since $G$ is acyclic, this is a path. Every path of $G$ lifts to $G'$ with the same weight, so distances agree, and the projection of a shortest path of $G'$ is a shortest path of $G$.

An algorithm for $G'$ therefore yields one for $G$. Construct the topology of $G'$ without any weight comparison, treating inter-triple edge weights as aliases of original edge weights and intra-triple weights as symbolic zeros. Answer a comparison of two walks of $G'$ by comparing their projections, or without a query if at least one projection is empty: a nonempty projected path is positive under every adversarial assignment, and two empty projections have equal weight. The projections are original paths of at most two edges (or empty paths), because the original tripartite graph is acyclic and has only two layers of edges. Thus even comparisons of cyclic walks in $G'$ reveal no additional weight information beyond the original path comparisons. For each original pair, project the path returned for a fixed choice of copies of its endpoints; this gives a shortest path or the correct unreachable indication, without weight queries. The induced family preserves the base and alternative assignments of the original adversary, so an algorithm for $G'$ needs $\Omega(n_0^3)=\Omega(n^3)$ comparisons in the worst case.

\emph{The contracted graph.} The zero components of $G'$ are the triples, so 
\[
\widehat{G'}=G
\quad\text{and}\quad
m_0(\widehat{G'})=\Theta(n^2).
\]
\end{proof}
Even for arbitrary shortest-path trees, a bound of the form 
\[
\mathcal{O}(n^2+nm_0(G)+m\log(m+1))
\]
is therefore impossible in the presence of zero-weight cycles. The quotient parameter of Theorem~\ref{thm:contract} is one way of accommodating this obstruction.

\section{Negative weights}\label{sec:neg}
A potential reduces the shortest-path problem with real weights and no negative cycles to one with non-negative weights. In the path-comparison model the reweighted lengths are not available as numerical values. A single potential suffices for comparing paths from a common source, but the ordered seed phase also compares edges from different sources. We use two potentials to define a seed priority representable by the weight of a walk, and show that its order suffices for the propagation argument.

Assume there is no negative cycle and let
\[h(v)\coloneqq \min_{z}\dist(z,v),\qquad \varphi(v)\coloneqq \min_{z}\dist(v,z),\]
realised by paths $\tau_v$ ending at $v$ and $\sigma_v$ starting at $v$ (empty paths allowed). The weights 
\[
w'(x,t)\coloneqq w(x,t)+\varphi(t)-\varphi(x)
\]
are non-negative and change all paths with fixed endpoints by the same amount, so canonical paths and $m^*$ are unchanged; as in~\cite[Section~5.2]{KKM26}, two paths from the same source are compared under $w'$ by comparing them extended with $\sigma$ at their ends. Write $\dist'$ for the distance function under $w'$. For edges with distinct tails we use the priority
\[\beta(x,t)\coloneqq h(x)+w(x,t)+\varphi(t)=w(\tau_x\circ(x,t)\circ\sigma_t),\]
the weight of a walk, so any two values of $\beta$ are compared by one path comparison.

\begin{lemma}[Two potentials]\label{lem:beta}
The following holds.
\begin{enumerate}
\renewcommand{\theenumi}{\roman{enumi}}
\item For a fixed tail $x$, $\beta(x,\cdot)$ orders the out-edges of $x$ as $w'$ does.
\item In the situation of Lemma~\ref{lem:C-order} under $w'$, suppose $c_x\ne\pi(x,t_x)$ and let $y$ be the penultimate vertex of $\pi(x,t_x)$. Then $\beta(y,t_x)<\beta(x,t_0)$.
\end{enumerate}
\end{lemma}
\begin{proof}
\begin{enumerate}
\renewcommand{\theenumi}{\roman{enumi}}
\item $\beta(x,t)=h(x)+\varphi(x)+w'(x,t)$.
\item Since $h(y)\leqslant h(x)+\dist(x,y)$ and $(y,t_x)$ ends a shortest path from $x$,
\begin{align*}
\beta(y,t_x)&\leqslant h(x)+\dist(x,y)+w(y,t_x)+\varphi(t_x)=h(x)+\dist(x,t_x)+\varphi(t_x)\\
&=h(x)+\varphi(x)+\dist'(x,t_x)<h(x)+\varphi(x)+w'(x,t_0)=\beta(x,t_0),
\end{align*}
where the strict inequality is the first step of Lemma~\ref{lem:C-order} for $w'$.
\end{enumerate}
\end{proof}

\begin{theorem}\label{thm:neg}
Given the potential walks $\tau_v,\sigma_v$ computed in time $t_{\mathrm{pot}}$ on a graph with no negative cycle, APSP with arbitrary real weights is solved in the path-comparison model in 
\[
\mathcal{O}(n^2+nm^*+m\log(m+1))+t_{\mathrm{pot}}
\]
time. If the preprocessing detects a negative cycle, the algorithm reports its existence and stops. If the potential computation uses $\mathcal{O}(n^2+m)$ space, so does the full algorithm.
\end{theorem}
\begin{proof}
We retain the original path representations and compare two candidates from the same source by appending $\sigma$ at their endpoints. Length and predecessor tie-breaks use the original paths, not the extended walks. The direct seeds are sorted by $(\beta,\mathrm{head},\mathrm{tail})$. Lemma~\ref{lem:beta}(i) guarantees the right local minimum and part (ii) guarantees the only strict precedence required in Lemma~\ref{lem:C-order}. The proof of the selection alternative works with $\beta$ as well. Represent each extension and each priority by a constant-size concatenation of references to the original path and the fixed potential walks. All other arguments apply to the non-negative reweighted graph; its canonical paths and essential edges are unchanged.
\end{proof}

\subsection{Computing the potentials by path comparisons}
Let $b^*$ count the negative edges in $\Ess$ (defined when no negative cycle exists), and let $\ell_-^*$ and $\ell_+^*$ count their distinct heads and tails, respectively. Let $\lambda_h$ be the maximum, over vertices $v$, of the minimum number of negative edges of any walk attaining $h(v)$, and let $\lambda_\varphi$ be the analogous quantity for $\varphi$. Put $\lambda\coloneqq \max(\lambda_h,\lambda_\varphi)$. Empty walks are allowed. Each potential has a canonical shortest-path witness between some pair of endpoints. Such a witness is simple and consists of essential edges; in particular, its negative edges have distinct heads and distinct tails. Hence $\lambda\leqslant\min(b^*,n-1,\ell_-^*,\ell_+^*)$. The algorithm need not know these parameters.

\begin{theorem}[Symbolic hybrid preprocessing]\label{thm:pot}
The two sets of potential walks can be obtained, or a negative cycle detected, in 
\[
\mathcal{O}((\lambda+1)(m+n\log(n+1)))
\]
time on negative-cycle-free graphs and 
\[
\mathcal{O}(n(m+n\log(n+1)))
\]
time otherwise. Space is $\mathcal{O}(n^2+m)$ in both cases. The preprocessing uses only path comparisons and ordinary data-structure operations; it compares walks with different endpoints and with the empty walk, which the model allows~\cite[Section~1.2]{KKM26}.
\end{theorem}
\begin{proof}
We classify the edges by comparing their weights with that of an empty walk. For $h$, let $h_i(v)$ be the best weight of a walk ending at $v$ with at most $i$ negative edges, starting anywhere. Initialise the labels $h_0(v)\gets 0$ for all $v$. Given a closed row of labels, take a snapshot and extend each label over every negative edge, retaining at each head the minimum of the old label and these extensions. Then run multisource Dijkstra on the non-negative edges with those initial labels. Initial labels may be negative: Dijkstra's settling argument needs only non-negative extension costs, and starts with all finite initial labels in its queue. Every walk with at most $i+1$ negative edges either has at most $i$ or decomposes at its final negative edge into an eligible prefix, that edge, and a non-negative suffix. The recurrence therefore computes $h_{i+1}$. All labels are represented walks; extension is by a reference, and all minimisations and heap operations compare two actual walks. A Fibonacci heap provides $\mathcal{O}(m+n\log(n+1))$ time per phase. For $\varphi$ we use the same procedure with reversed incidence, representing the walk in the original direction and prepending rather than appending edges. No comparison of disconnected sums is needed.

Before every subsequent phase, we test all negative edges for a strict improvement using the current closed labels. If none exists, the labels satisfy all edge inequalities, hence are feasible potentials; since they are attained walk weights, feasibility and the zero initial upper bounds imply they equal the desired minima (sum the inequalities along any walk). A feasible potential also rules out a negative cycle. In the absence of negative cycles, the exact labels have been reached after $\lambda_h$ or $\lambda_\varphi$ phases respectively. If the test still finds an improvement after $n-1$ phases, the graph has a negative cycle: otherwise every minimum has a simple witness with at most $n-1$ edges. This detects such cycles even in disconnected graphs.

For space, retain the $\mathcal{O}(n)$ chosen initial labels of each phase after the simultaneous negative pass, together with the $\mathcal{O}(n)$ settled labels of its Dijkstra closure. A negative-pass candidate references only the snapshot of the preceding phase; a Dijkstra candidate references only a settled label in the current phase. Discard replaced, unreferenced tentative candidates immediately, using at most $\mathcal{O}(n)$ active heap labels. Thus each completed phase adds $\mathcal{O}(n)$ persistent nodes, and at most $n$ phases are needed. Both directions and the graph fit in $\mathcal{O}(n^2+m)$ space. Negative cycles may be reported by a flag; an explicit cycle witness is not required by the output specification.
\end{proof}
\begin{corollary}\label{cor:neg}
In the absence of negative cycles the path-comparison time bound is
\[
\mathcal{O}\bigl(n^2+nm^*+m\log(m+1)+(\lambda+1)(m+n\log(n+1))\bigr).
\]
In particular one can replace $\lambda$ by $\min(b^*,n-1,\ell_-^*,\ell_+^*)$, or by the corresponding weaker bounds using all negative edges. If a negative cycle exists, it is detected within the preprocessing bound of Theorem~\ref{thm:pot}.
\end{corollary}
Cantone and Faro~\cite{CF14} study shortest-path algorithms parametrised by the number of distinct heads of negative edges, or by the number of their distinct tails upon reversing the graph. Let $\ell$ be the smaller of these two numbers. Since $\lambda\leqslant\ell$ and $m=\mathcal{O}(n^2)$, Corollary~\ref{cor:neg} gives, in particular, the bound
\[
\mathcal{O}(nm^*+n^2\log(n+1)+\ell n^2).
\]
This is of the order of the APSP bound stated in~\cite[Section~5.1]{CF14}. The derivation of that bound for Algorithm~2 of~\cite{CF14}, however, invokes the non-negative-weight analysis of \algname{Hidden Paths} on an augmented graph that may still contain negative edges. In that setting a non-essential edge may be extracted as a single-edge path before a lighter path between its endpoints is discovered, so the usual charging of propagation work to essential edges does not apply. Our bound is independent of that analysis and retains the finer parameters $\lambda$ and $m$.

The hybrid recurrence is related to the hybrid Bellman--Ford--Dijkstra method of~\cite{DI17}. For the comparison--addition model a single numerical potential suffices, via a super-source or super-sink, and the corresponding preprocessing term is $t_{\mathrm{SSSP}}(n+1,m+n)$ plus input initialisation, where $t_{\mathrm{SSSP}}(n',m')$ is the time of a single-source solver on $n'$ vertices and $m'$ edges. The space of that alternative is governed by the chosen SSSP routine.

\section{Certificates and repair}\label{sec:cert}
Returning to non-negative weights, the ordering cost in Theorem~\ref{thm:time} can be reduced if a smaller subgraph is known to contain the essential edges. We need a test for this property that uses only the shortest paths of the smaller graph. For $\mathcal{F}\subseteq \mathcal{E}$ we write $\dist_{\mathcal{F}}$ for distances in $(\mathcal{V},\mathcal{F})$, with $\dist_{\mathcal{F}}(u,v)\coloneqq +\infty$ for unreachable pairs, and call
\[
\mathcal{X}(\mathcal{F})\coloneqq \{(u,v)\in \mathcal{E}\setminus \mathcal{F}:\ \dist_{\mathcal{F}}(u,v)\geqslant w(u,v)\}
\]
the \emph{violating} edges of $\mathcal{F}$: the excluded edges that $\mathcal{F}$ does not strictly dominate. In a graph without negative cycles, distance preservation alone is equivalent to the condition $\dist_{\mathcal{F}}(u,v)\leqslant w(u,v)$ for every excluded edge: replacing each excluded edge of a path by a witness in $\mathcal{F}$ proves sufficiency, and equality of the distance matrices implies necessity. The strict inequality used here ensures preservation of all essential edges, including ties.

\paragraph{A sorting-free canonical solver.} For APSP calls on non-negatively weighted subgraphs that do not use weight ordering, we employ the following variant of Algorithms~\ref{alg:procs} and~\ref{alg:round}. Omit the sorting and the direct pointers; after the certified scans and \algname{Additional}, submit every outgoing edge from its own source, in arbitrary order, with \algname{Additional} after each submission. As far as the seed phase is concerned, the proof of Theorem~\ref{thm:correct} requires that the exact direct candidate from the penultimate vertex eventually be submitted and that propagation reach a fixed point. Both conditions hold in this variant. The charging proof of Theorem~\ref{thm:time} applies with $\mathcal{E}$ in place of $\Ess$ when bounding pushes and notifications, and the direct-edge scans take $\mathcal{O}(nm)$ time over all rounds. This gives a sorting-free canonical solver with $\mathcal{O}(n^2+nm)$ time and $\mathcal{O}(n^2+m)$ space. In Sections~\ref{sec:cert}--\ref{sec:hard}, a call to base \PRR{} means this canonical implementation on the specified subgraph.

\subsection{Certification and repair}
\begin{proposition}[Subgraph certificate]\label{prop:cert}
For $\mathcal{F}\subseteq \mathcal{E}$, $\Ess\subseteq \mathcal{F}$ if and only if $\mathcal{X}(\mathcal{F})=\emptyset$. For non-negative weights the condition can be tested and, on success, $\Ess$ and all canonical paths recovered in 
\[
\mathcal{O}(n^2+n|\mathcal{F}|+m)
\]
time.
\end{proposition}
\begin{proof}
If $\mathcal{F}$ contains $\Ess$, every canonical path is contained in $\mathcal{F}$, so its distances agree with those of $G$, and an excluded edge is non-essential and hence strictly dominated. Conversely, every excluded edge is strictly dominated by a walk in $\mathcal{F}$ and therefore in $G$; no shortest path of $G$ can use it, so $\Ess\subseteq \mathcal{F}$. We compute APSP in $(\mathcal{V},\mathcal{F})$ by base \PRR{} in $\mathcal{O}(n^2+n|\mathcal{F}|)$ time. An excluded edge is violating if its head is unreachable from its tail in $(\mathcal{V},\mathcal{F})$; for every other excluded edge, we compare the represented shortest path with the edge. On success, the edges of $\mathcal{F}$ with $\dist_{\mathcal{F}}(u,v)=w(u,v)$ are exactly $\Ess$. If the APSP routine returns only predecessors, we memoise each path as a reference to its predecessor path followed by the last edge; this costs $\mathcal{O}(n^2)$. All tests are path comparisons. With negative weights and no negative cycle in $(\mathcal{V},\mathcal{F})$, the test uses the canonical paths of $(\mathcal{V},\mathcal{F})$, which can be computed by Theorem~\ref{thm:neg} and Corollary~\ref{cor:neg}; a successful certificate also shows that $G$ has no negative cycle when $\mathcal{F}$ has none, since every excluded edge of a negative closed walk can be replaced by its strictly lighter witness in $\mathcal{F}$.
\end{proof}

\begin{lemma}[Nearest edges]\label{lem:nearest}
Let the weights be non-negative. If $(x,t)$ is not essential, the first edge $(x,c)$ and the last edge $(y,t)$ of $\pi(x,t)$ are essential and 
\[
w(x,c),w(y,t)\leqslant\dist(x,t)<w(x,t).
\]
In particular every minimum-weight out-edge and every minimum-weight in-edge of a vertex is essential.
\end{lemma}
\begin{proof}
Both edges are essential by subpath closure, and each weighs at most $\dist(x,t)$ because the rest of $\pi(x,t)$ has non-negative weight; $\dist(x,t)<w(x,t)$ because the graph is simple and $(x,t)$ is not essential. A minimum-weight out-edge or in-edge therefore cannot be non-essential.
\end{proof}

If the certificate fails, it suffices to add the violating edges.

\begin{proposition}[One-shot repair]\label{prop:repair}
For every $\mathcal{F}\subseteq \mathcal{E}$, $\Ess\subseteq \mathcal{F}\cup \mathcal{X}(\mathcal{F})$, and $G$ and $(\mathcal{V},\mathcal{F}')$, where 
$\mathcal{F}'\coloneqq \mathcal{F}\cup \mathcal{X}(\mathcal{F})$, have the same distances, canonical paths and essential edges. Consequently, for non-negative weights, APSP can be solved in 
\[
\mathcal{O}\bigl(n^2+n(|\mathcal{F}|+|\mathcal{X}(\mathcal{F})|)+m\bigr)
\]
time by two runs of base \PRR{} and one scan of the edges, with no sorting; or, running \EPRR{} on $\mathcal{F}$ and on $\mathcal{F}'$, in
\[
\mathcal{O}\bigl(n^2+n(m_{\mathcal{F}}^*+m^*)+m+|\mathcal{F}|\log(|\mathcal{F}|+1)+|\mathcal{F}'|\log(|\mathcal{F}'|+1)\bigr)
\]
time, where $m_{\mathcal{F}}^*$ is the number of essential edges of $(\mathcal{V},\mathcal{F})$.
\end{proposition}
\begin{proof}
If $(u,v)\in\Ess\setminus \mathcal{F}$, then 
\[
\dist_{\mathcal{F}}(u,v)\geqslant\dist(u,v)=w(u,v),
\]
so $(u,v)\in \mathcal{X}(\mathcal{F})$. Since $\mathcal{F}'$ contains every canonical path of $G$ and every path of $\mathcal{F}'$ is a path of $G$, the canonical paths, distances and essential edges coincide. The first run gives $\dist_{\mathcal{F}}$; each excluded edge is compared once with the represented path; the second run, on $\mathcal{F}'$, gives the output, and $m_{\mathcal{F}'}^*=m^*$.
\end{proof}
The repair works for any $\mathcal{F}$. Its second APSP computation can be restricted further by removing the non-essential edges of $(\mathcal{V},\mathcal{F})$ before adjoining $\mathcal{X}(\mathcal{F})$.

\begin{proposition}[Reduction of the repaired graph]\label{prop:reduce}
Let $(\mathcal{V},\mathcal{F})$ have no negative cycle and let $\mathcal{F}^*$ be the set of essential edges of $(\mathcal{V},\mathcal{F})$. Then $\mathcal{X}(\mathcal{F}^*)=\mathcal{X}(\mathcal{F})$. If $G$ has no negative cycle, 
\[
G'\coloneqq (\mathcal{V},\mathcal{F}^*\cup \mathcal{X}(\mathcal{F}))
\]
has the same distances, canonical paths and essential edges as $G$, and 
\[
|\mathcal{F}^*\cup \mathcal{X}(\mathcal{F})|=m_{\mathcal{F}}^*+|\mathcal{X}(\mathcal{F})|.
\]
Moreover $G$ has a negative cycle if and only if $G'$ has one.
\end{proposition}
\begin{proof}
$(\mathcal{V},\mathcal{F}^*)$ contains every canonical path of $(\mathcal{V},\mathcal{F})$, so $\dist_{\mathcal{F}^*}=\dist_{\mathcal{F}}$; hence an edge outside $\mathcal{F}$ is violating for $\mathcal{F}^*$ exactly when it is violating for $\mathcal{F}$. An edge of $\mathcal{F}\setminus \mathcal{F}^*$ is not essential in $(\mathcal{V},\mathcal{F})$, so $\dist_{\mathcal{F}}(u,v)<w(u,v)$ and it is not violating for $\mathcal{F}^*$. Thus $\mathcal{X}(\mathcal{F}^*)=\mathcal{X}(\mathcal{F})$, and the second assertion follows from Proposition~\ref{prop:repair} applied to $\mathcal{F}^*$. Every edge of $\mathcal{E}$ outside $\mathcal{F}^*\cup \mathcal{X}(\mathcal{F})$ is strictly dominated by a walk of $\mathcal{F}^*$; replacing such edges in a negative closed walk of $G$ gives a negative closed walk of $G'$, and the converse follows from $G'\subseteq G$.
\end{proof}

\begin{corollary}[Bounds from a certified set and its residual]\label{cor:weak}
Let the weights be non-negative.
\begin{enumerate}
\item If $\Ess\subseteq \mathcal{F}\subseteq \mathcal{E}$, then \EPRR{} run on $(\mathcal{V},\mathcal{F})$ returns the distances and canonical paths of $G$ in $\mathcal{O}\bigl(n^2+nm^*+|\mathcal{F}|\log(|\mathcal{F}|+1)\bigr)$ time.
\item If some $\mathcal{F}_{\mathrm{cert}}\subseteq\Ess$ can be computed in $\mathcal{O}(n^2+nm^*+m)$ time and 
\[
|\mathcal{X}(\mathcal{F}_{\mathrm{cert}})|\log(|\mathcal{X}(\mathcal{F}_{\mathrm{cert}})|+1)=\mathcal{O}(n^2+nm^*),
\]
then APSP can be solved in $\mathcal{O}(n^2+nm^*+m)$ time.
\end{enumerate}
\end{corollary}
\begin{proof}
For (1): as in the proof of Proposition~\ref{prop:repair}, $(\mathcal{V},\mathcal{F})$ contains every canonical path of $G$ and every path of $(\mathcal{V},\mathcal{F})$ is a path of $G$. Hence distances, canonical paths and essential edges coincide, so $(\mathcal{V},\mathcal{F})$ has exactly $m^*$ essential edges. Theorem~\ref{thm:time} applied to $(\mathcal{V},\mathcal{F})$ gives the bound.

For (2): every edge of $\mathcal{F}_{\mathrm{cert}}$ is a shortest path of $G$, and therefore of $(\mathcal{V},\mathcal{F}_{\mathrm{cert}})$, so 
\[
m_{\mathcal{F}_{\mathrm{cert}}}^*\leqslant|\mathcal{F}_{\mathrm{cert}}|\leqslant m^*.
\]
We apply Proposition~\ref{prop:repair} with $\mathcal{F}=\mathcal{F}_{\mathrm{cert}}$ and $\mathcal{F}'=\mathcal{F}_{\mathrm{cert}}\cup \mathcal{X}(\mathcal{F}_{\mathrm{cert}})$. Two terms remain to be bounded. First, 
\[
|\mathcal{F}_{\mathrm{cert}}|\log(|\mathcal{F}_{\mathrm{cert}}|+1)\leqslant m^*\log(n^2+1)=\mathcal{O}(nm^*).
\]
Second, 
\[
|\mathcal{F}'|\leqslant2\max\{|\mathcal{F}_{\mathrm{cert}}|,|\mathcal{X}(\mathcal{F}_{\mathrm{cert}})|\},
\]
so 
\[
|\mathcal{F}'|\log(|\mathcal{F}'|+1)=\mathcal{O}\bigl(|\mathcal{F}_{\mathrm{cert}}|\log n+|\mathcal{X}(\mathcal{F}_{\mathrm{cert}})|\log(|\mathcal{X}(\mathcal{F}_{\mathrm{cert}})|+1)+|\mathcal{X}(\mathcal{F}_{\mathrm{cert}})|\bigr),
\]
which is $\mathcal{O}(n^2+nm^*+m)$.
\end{proof}

Corollary~\ref{cor:weak} permits the residual to contain $\mathcal{O}((n^2+nm^*)/\log n)$ edges, provided that the certified set is obtained within the desired time bound.

\subsection{Nearest edges and essential depth}
For an integer $k\geqslant0$, let $\mathcal{F}_k$ consist of the first $k$ out-edges of every vertex, in the order $(w,\mathrm{head})$ (or all its out-edges if there are fewer than $k$). Define $\mathcal{F}_k^\pm$ by adjoining the first $k$ in-edges of every vertex in the order $(w,\mathrm{tail})$.

\begin{corollary}[Nearest-neighbour repair]\label{cor:nearest}
Put $x_1\coloneqq |\mathcal{X}(\mathcal{F}_1)|$. For non-negative weights, APSP can be solved in 
\[
\mathcal{O}\bigl(n^2+nm^*+m+x_1\log(x_1+1)\bigr)
\]
time in the path-comparison model. Since $x_1\leqslant m$, this is never asymptotically worse than Theorem~\ref{thm:time}.
\end{corollary}
\begin{proof}
$\mathcal{F}_1\subseteq\Ess$ by Lemma~\ref{lem:nearest} and $|\mathcal{F}_1|\leqslant n$. $\mathcal{F}_1$ has out-degree at most one. From each source follow the successive outgoing edges until no such edge exists or a vertex repeats, storing a path to each newly reached vertex. These paths are canonical in $(\mathcal{V},\mathcal{F}_1)$, since each reachable vertex has just one simple path from the source. This computes the represented distances $\dist_{\mathcal{F}_1}$ in $\mathcal{O}(n^2)$ time. The bound then follows from Proposition~\ref{prop:repair} with \EPRR{} on $\mathcal{F}'$.
\end{proof}
The same holds with $\mathcal{F}_1^\pm$, containing also one minimum-weight in-edge of each vertex: $\mathcal{F}_1^\pm\subseteq\Ess$, $|\mathcal{F}_1^\pm|\leqslant2n$, base \PRR{} on it costs $\mathcal{O}(n^2)$, and $\mathcal{X}(\mathcal{F}_1^\pm)\subseteq \mathcal{X}(\mathcal{F}_1)$ because adding edges can only shorten distances. For $\mathrm{ChainShort}_n$ (a chain $c_0\to\dots\to c_{n-1}$ of weight $w_0$ and all shortcuts $c_i\to c_j$, $j\geqslant i+2$, of weight $(j-i)w_0+\delta_{ij}$ with $0<\delta_{ij}<w_0$) we have $m=\Theta(n^2)$, $m^*=n-1$, $\mathcal{F}_1$ is the chain and $x_1=0$. Corollary~\ref{cor:nearest} gives $\mathcal{O}(n^2)$ time, whereas comparison sorting of the input edges can require $\Theta(n^2\log n)$ comparisons in the worst case over the perturbations $\delta_{ij}$. For example, for each of $\Theta(n)$ spans between $2$ and $\lfloor n/2\rfloor$, the $\Theta(n)$ perturbations of that span can induce an arbitrary order.

The nearest-neighbour construction uses one edge per incidence list. For longer prefixes, the relevant parameter is the largest position occupied by an essential edge in these lists.
\begin{definition}
The \emph{essential depth} $\Depth_x$ of a vertex $x$ is the largest position of an essential out-edge in its out-list sorted by $(w,\mathrm{head})$ ($0$ if $x$ has no essential out-edge), and $\Depth\coloneqq \max_x\Depth_x$. Put 
\[
f(k)\coloneqq |\mathcal{F}_k|=\sum_x\min\{k,\deg^+(x)\},
\quad
x_k\coloneqq |\mathcal{X}(\mathcal{F}_k)|,
\]
and let $m_k^*$ denote the number of essential edges of $(\mathcal{V},\mathcal{F}_k)$.
\end{definition}

\begin{proposition}\label{prop:fk-eq}
For every $k\geqslant1$: $\Ess\subseteq \mathcal{F}_k$ if and only if $k\geqslant\Depth$, if and only if $x_k=0$.
\end{proposition}
\begin{proof}
The first equivalence is the definition of $\Depth$; the second is Proposition~\ref{prop:cert}.
\end{proof}

\begin{proposition}[Repair from the $k$ lightest out-edges]\label{prop:fk}
For non-negative weights and every $k\geqslant1$, APSP can be solved in
\[
\mathcal{O}\bigl(n^2+n(m^*+m_k^*)+m+(f(k)+x_k)\log(f(k)+x_k+1)\bigr)
\]
time in the path-comparison model. If $k\geqslant\Depth$, the certificate succeeds on $\mathcal{F}_k$, no second run is needed, and the bound is 
\[
\mathcal{O}(n^2+nm^*+m+f(k)\log(f(k)+1)).
\]
\end{proposition}
\begin{proof}
$\mathcal{F}_k$ is obtained by linear-time selection in each out-list, with $\mathcal{O}(m)$ comparisons, each between two edges with the same tail. The claimed bound follows from Proposition~\ref{prop:repair} with $\mathcal{F}=\mathcal{F}_k$. If $k\geqslant\Depth$, Proposition~\ref{prop:fk-eq} gives $\mathcal{X}(\mathcal{F}_k)=\emptyset$, and the essential edges of $(\mathcal{V},\mathcal{F}_k)$ are those of $G$.
\end{proof}
Since the depth $\Depth$ is generally unknown, we increase a time budget rather than the prefix length itself: an attempt on a prefix that contains many spurious essential edges is interrupted if its cost exceeds the budget. The probabilistic antecedent of light-edge prefixes is discussed in Section~\ref{sec:related}.

\begin{theorem}[Adaptive depth]\label{thm:adaptive}
For non-negative weights, APSP can be solved deterministically in the path-comparison model in
\[
\mathcal{O}\bigl(n^2+nm^*+m+f(\Depth)\log(n+1)\bigr)
\]
time and $\mathcal{O}(n^2+m)$ space, without knowing $m^*$ or $\Depth$.
\end{theorem}
\begin{proof}
If $m=0$, return the empty predecessor structure (with the diagonal convention) in $\mathcal{O}(n^2)$ time. Otherwise compute the frequency table of the out-degrees; the differences 
\[
f(k)-f(k-1)=|\{x:\deg^+(x)\geqslant k\}|
\]
give all $f(k)$ for $0\leqslant k\leqslant \Delta^+$ in $\mathcal{O}(n+m)$ time. A scan of this table in each attempt costs $\mathcal{O}(n)$; no edge ordering is required. Initialise the budget $b_{\mathrm{bud}}\gets n^2+m$. In each attempt let $k$ be the largest integer with 
\[
f(k)\lceil\log_2(n+1)\rceil\leqslant b_{\mathrm{bud}}
\]
(at least $1$, since $f(1)\leqslant n$, and at most $\Delta^+$), build $\mathcal{F}_k$ by selection, run \EPRR{} on $(\mathcal{V},\mathcal{F}_k)$ and stop it after $cb_{\mathrm{bud}}$ steps, for a constant $c$ fixed below. If it finishes, test the certificate of Proposition~\ref{prop:cert}; on success return its output, which is the output for $G$. Otherwise assign $b_{\mathrm{bud}}\gets 2b_{\mathrm{bud}}$ and repeat, freeing all data of the attempt.

Every attempt costs $\mathcal{O}(b_{\mathrm{bud}})$: selection and the certificate test cost $\mathcal{O}(m)\leqslant \mathcal{O}(b_{\mathrm{bud}})$, and the run is stopped after $cb_{\mathrm{bud}}$ steps. Let 
\[
T\coloneqq n^2+nm^*+m+f(\Depth)\lceil\log_2(n+1)\rceil.
\]
Since $f$ is non-decreasing, once $b_{\mathrm{bud}}\geqslant T$ the chosen $k$ satisfies $k\geqslant\Depth$, so $\Ess\subseteq \mathcal{F}_k$ and $m_k^*=m^*$. By Theorem~\ref{thm:time} the run then costs at most 
\[
c_0\bigl(n^2+nm^*+f(k)\log(f(k)+1)\bigr)
\]
for a constant $c_0$, and 
\[
f(k)\log(f(k)+1)\leqslant 2f(k)\lceil\log_2(n+1)\rceil\leqslant2b_{\mathrm{bud}}
\]
because $f(k)\leqslant n^2$; with $c\coloneqq 3c_0$ the run finishes and the certificate succeeds by Proposition~\ref{prop:fk-eq}. An earlier attempt can succeed only if its $k$ is already at least $\Depth$, in which case its output is correct. The budgets form a geometric series ending below $2T$, so the total time is $\mathcal{O}(T)$.
\end{proof}
Since $f(\Depth)\leqslant m$, the bound is never worse than that of Theorem~\ref{thm:time}, and it is 
\[
\mathcal{O}(n^2+nm^*+m)
\]
whenever $\Depth=\mathcal{O}(n/\log n)$.

\begin{proposition}[Bidirectional depth]\label{prop:bidir}
For an edge $e=(u,v)$ let $\rank^+(e)$ be its position in the out-list of $u$ sorted by $(w,\mathrm{head})$ and $\rank^-(e)$ its position in the in-list of $v$ sorted by $(w,\mathrm{tail})$; let 
\[
\BiDepth\coloneqq \max_{e\in\Ess}\min\{\rank^+(e),\rank^-(e)\},
\]
and let $g(k)\coloneqq |\mathcal{F}_k^\pm|\leqslant\min\{2nk,m\}$ (set $g(0)\coloneqq 0$ and $\BiDepth\coloneqq 0$ when $\Ess=\emptyset$). Then $\Ess\subseteq \mathcal{F}_k^\pm$ if and only if $k\geqslant\BiDepth$, if and only if $\mathcal{X}(\mathcal{F}_k^\pm)=\emptyset$, and APSP can be solved in 
\[
\mathcal{O}\bigl(n^2+nm^*+m+g(\BiDepth)\log(n+1)\bigr)
\]
time without knowing $\BiDepth$. Alternating the steps of this procedure and of Theorem~\ref{thm:adaptive} gives the minimum of the two bounds.
\end{proposition}
\begin{proof}
The equivalences follow from the ranks and Proposition~\ref{prop:cert}. To use the preceding budget argument without constructing the union for every value of $k$, we estimate its cardinality by counting selected incidences. Define
\[
b(k)\coloneqq \sum_x\min\{k,\deg^+(x)\}+\sum_x\min\{k,\deg^-(x)\}.
\]
Then $g(k)\leqslant b(k)\leqslant2g(k)$, because each selected edge is counted once or twice. We compute the table of $b(k)$ using the two degree histograms, as in Theorem~\ref{thm:adaptive}. If $m=0$ return immediately. Otherwise use the budget-doubling procedure of that theorem with $b$ in place of $f$, initialising $b_{\mathrm{bud}}\gets 2(n^2+m)$ so that $k=1$ is affordable. Select the largest $k$ up to the maximum incident list length with $b(k)\lceil\log_2(n+1)\rceil\leqslant b_{\mathrm{bud}}$, construct the union of the two kinds of prefixes in $\mathcal{O}(m)$ time by linear-time selection and edge marking, and run the same capped APSP and certificate test. Once $b_{\mathrm{bud}}$ is at least 
\[
2(n^2+nm^*+m+b(\BiDepth)\lceil\log_2(n+1)\rceil),
\]
the chosen prefix contains $\Ess$ and the cap can be chosen to allow the run to finish, since 
\[
g(k)\log(g(k)+1)\leqslant2b_{\mathrm{bud}}.
\]
The same geometric-series argument gives the claimed bound using $b(\BiDepth)\leqslant2g(\BiDepth)$. Both algorithms use $\mathcal{O}(n^2+m)$ space; alternating unit steps of the two runs and returning the first certified answer multiplies time and space by at most a constant.
\end{proof}
Always $\BiDepth\leqslant\Depth$. The inequality may be strict by a linear factor (Section~\ref{sec:hard}).

\subsection{Hubs and composition}
A candidate subgraph may also be obtained by deleting edges for which a shorter path is already known. The following two constructions use, respectively, distances through selected vertices and essential subgraphs of smaller graphs.

\begin{proposition}[Hub pruning]\label{prop:hub}
For any set $\mathcal{K}$ of $k$ vertices, remove an edge $(u,v)$ if, for some $h\in \mathcal{K}$, 
\[
\dist(u,h)+\dist(h,v)<w(u,v).
\]
The resulting graph preserves all shortest paths. For non-negative weights, if $m_{\mathcal{K}}$ edges survive, the preprocessing followed by \EPRR{} costs
\[
\mathcal{O}\bigl(n^2+nm^*+m_{\mathcal{K}}\log(m_{\mathcal{K}}+1)+k(m+n\log(n+1))+m\bigr).
\]
\end{proposition}
\begin{proof}
For each hub compute the two distance rows (forward and reverse SSSP on the original graph) and scan the edges. Concatenation through the hub is a witness of strict dominance. All removed edges are non-essential, even if the witnesses themselves use other removed edges, since no original shortest path contains a non-essential edge. The stated time follows from Dijkstra with Fibonacci heaps and Theorem~\ref{thm:time}. Symbolic path comparisons suffice by concatenating the two witnesses; unreachable pairs are skipped.
\end{proof}
For both $\mathrm{ChainFan}_{k,\alpha}$ and $\mathrm{StrongChainFan}_{k,\alpha}$ (Definition~\ref{def:chainfan}), the single hub $\mathcal{K}\coloneqq\{c_k\}$ removes all heavy edges: for each such edge $(c_i,t_j)$, 
\[
\dist(c_i,c_k)+\dist(c_k,t_j)\leqslant k-i+1<w(c_i,t_j).
\]
By Proposition~\ref{prop:chainfan}, only $\Theta(n)$ edges survive, so Proposition~\ref{prop:hub} gives $\mathcal{O}(n^2)$ time for every $\alpha\in[0,1]$, including the dense case $\alpha=1$. How to select effective hubs within the target time bound remains open.

\begin{proposition}[Compositional pruning]\label{prop:union}
For edge subsets $\mathcal{E}_1,\mathcal{E}_2$ with union $\mathcal{E}$ and corresponding graphs $G_1,G_2$, we have 
\[
\Ess(G_1\cup G_2)\subseteq \Ess(G_1)\cup \Ess(G_2).
\]
Consequently the union of the two essential subgraphs preserves all shortest paths of the union graph.
\end{proposition}
\begin{proof}
An edge non-essential in a subgraph containing it is strictly dominated there; adding edges preserves its dominance. The inclusion follows, and Proposition~\ref{prop:cert} gives the distance-preservation assertion.
\end{proof}
Divide-and-conquer strategies based on this inclusion are correct but not necessarily efficient: intermediate subgraphs may keep many edges that are not essential in $G$.

\subsection{Output counting and verification}
\begin{remark}[Counting and verification]\label{rem:counting}
Fix the topology of $G$ and the cardinality $m^*$. For a fixed essential set $\mathcal{F}$ of this cardinality, each entry of the predecessor matrix is either \texttt{nil} or an essential in-neighbour of its target. If $\deg^-_{\mathcal{F}}(t)$ is its in-degree in $(\mathcal{V},\mathcal{F})$, there are at most 
\[
\prod_t(1+\deg^-_{\mathcal{F}}(t))^n
\]
matrices. Concavity of the logarithm and 
\[
\sum_t \deg^-_{\mathcal{F}}(t)=m^*
\]
give a bound uniform over $\mathcal{F}$. Thus the total number of outputs is at most
\[
\binom{m}{m^*}(1+m^*/n)^{n^2}
\leqslant 2^{\,m^*\log_2(em/m^*)\,+\,n^2\log_2(1+m^*/n)}=2^{\,\mathcal{O}(n^2+nm^*)},
\]
with the zero-cardinality term interpreted as zero.

A claimed output, consisting of a set $\mathcal{F}$ of $f$ declared essential edges and a predecessor matrix, can be verified with at most $m-f+nf$ path comparisons and $\mathcal{O}(n^2+nf+m)$ ordinary work. For a correct output $f=m^*$.
\begin{itemize}
\item Check that $\mathcal{F}\subseteq \mathcal{E}$, that each row represents a tree on its declared reachable vertices rooted at its source (with \texttt{nil} on the diagonal and for unreachable vertices), and that every tree edge belongs to $\mathcal{F}$. Check closure of each reachable set under edges of $\mathcal{F}$, and that $\ds{P}[u,v]=u$ for every $(u,v)\in \mathcal{F}$. Represent the tree paths by references, using tree order, and record their weight--length pairs $\ds{D}[s,v]$ symbolically, with $\ds{D}[s,s]\coloneqq (0,0)$.
\item For each excluded edge $(u,v)$, require a represented path from $u$ to $v$ and compare it with the edge; it must be strictly lighter.
\item For each source $s$ and each $(u,v)\in \mathcal{F}$ with $u$ reachable, check 
\[
\ds{D}[s,v]\leqslant \ds{D}[s,u]+(w(u,v),1)
\]
in lexicographic order. In case of equality and $v\ne s$, also require $\ds{P}[s,v]\leqslant u$. For $v=s$ only the pair inequality is needed. This takes at most one path comparison, followed by integer comparisons.
\end{itemize}
The tree paths and closure checks certify reachability in $(\mathcal{V},\mathcal{F})$. Telescoping the pair inequalities along any walk in $(\mathcal{V},\mathcal{F})$ shows that the represented pair is minimum, since it is itself attained by a tree path. For a reachable $v\ne s$, the possible predecessors of minimum weight--length paths are exactly the incoming tails attaining equality in the last test. Such a tail has a minimum path with one fewer edge; extending it cannot create a cycle in a minimum pair. The identifier inequality therefore selects the smallest feasible predecessor. Induction on the minimum number of edges then proves optimality under the reversed-sequence tie-break. The excluded-edge witnesses in $\mathcal{F}$ show that all omitted arcs are strictly dominated in $G$; by Proposition~\ref{prop:cert}, $\mathcal{F}$ contains $\Ess$ and all canonical paths in $G$. Conversely, the direct-predecessor checks and optimality in $\mathcal{F}$ imply every declared edge is essential, since distances in $\mathcal{F}$ and $G$ coincide. Thus the verification accepts exactly the required outputs.

For fixed $m^*$, the elementary information lower bound obtained by counting these outputs is at most of order $n^2+nm^*$. The verification bound concerns a supplied certificate; the cost of finding one is a separate question. A stronger lower bound for dense graphs with $m^*=\mathcal{O}(n)$ would need further arguments about the permitted queries. This is a parameter-sensitive illustration of the weakness of information bounds for shortest distances observed by Graham, Yao and Yao~\cite{GYY80}.
\end{remark}

\section{The minimum violating edge and sorting-free rounds}\label{sec:rounds}
One-shot repair adds every violating edge, potentially reintroducing a large part of the input. We seek a rule that certifies a subset of $\mathcal{X}(\mathcal{F})$ without adding non-essential edges. The lightest violating edge gives a starting point.

\begin{lemma}[Minimum violating edge]\label{lem:minviol}
Let the weights be non-negative and $\mathcal{F}\subseteq \mathcal{E}$. If $\mathcal{X}(\mathcal{F})\neq\emptyset$, every minimum-weight edge of $\mathcal{X}(\mathcal{F})$ is essential.
\end{lemma}
\begin{proof}
Let $e=(u,v)$ be a minimum-weight edge of $\mathcal{X}(\mathcal{F})$ and suppose it is not essential. Then $\rho\coloneqq \pi(u,v)$ has weight $w(\rho)<w(e)$ and, weights being non-negative, every edge $a$ of $\rho$ has 
\[
w(a)\leqslant w(\rho)<w(e).
\]
All edges of $\rho$ are essential. If they all belonged to $\mathcal{F}$, $\rho$ would dominate $e$ strictly in $\mathcal{F}$, contradicting $e\in \mathcal{X}(\mathcal{F})$; so some edge $a$ of $\rho$ lies outside $\mathcal{F}$, and $a\in \mathcal{X}(\mathcal{F})$ by Proposition~\ref{prop:repair}. Since $w(a)<w(e)$, this contradicts the minimality of $e$.
\end{proof}
Lemma~\ref{lem:minviol} extends the increasing-weight principle underlying McGeoch's \algname{short}~\cite[Theorem~3.1]{McG95} to an arbitrary current subgraph $\mathcal{F}$, non-negative weights and our tie convention. See also~\cite{Dui07,KKP93}. The distances in $\mathcal{F}$ allow several missing edges to be certified simultaneously: a lighter alternative path would have to contain a first (or a last) violating edge. This gives a sufficient criterion for membership in $\Ess$, complementary to the arc-elimination rules of~\cite{Dui07}.

\begin{proposition}[Batch certification]\label{prop:batch}
Let the weights be non-negative, $\mathcal{F}\subseteq \mathcal{E}$, and $(u,v)\in \mathcal{X}(\mathcal{F})$. If
\[
w(u,v)\ \leqslant\ \dist_{\mathcal{F}}(u,z)+w(z,z')\qquad\text{for every }(z,z')\in \mathcal{X}(\mathcal{F})\setminus\{(u,v)\},
\]
then $(u,v)$ is essential. Given the rows of $\dist_{\mathcal{F}}$, the edges satisfying the criterion can be found with $\mathcal{O}(n^2+m)$ path comparisons.
\end{proposition}
\begin{proof}
Suppose $(u,v)$ is not essential and let $\rho\coloneqq \pi(u,v)$, so $w(\rho)<w(u,v)$ and $\rho\neq(u,v)$. Not all edges of $\rho$ lie in $\mathcal{F}$, otherwise 
\[
\dist_{\mathcal{F}}(u,v)\leqslant w(\rho)<w(u,v).
\]
Let $(z,z')$ be the first edge of $\rho$ outside $\mathcal{F}$. It is essential by Lemma~\ref{lem:subpath} and outside $\mathcal{F}$, hence belongs to $\mathcal{X}(\mathcal{F})$ by Proposition~\ref{prop:repair}; it differs from $(u,v)$. The prefix of $\rho$ up to $z$ lies in $\mathcal{F}$, so $\dist_{\mathcal{F}}(u,z)$ is at most its weight, and by non-negativity of the suffix 
\[
\dist_{\mathcal{F}}(u,z)+w(z,z')\leqslant w(\rho)<w(u,v),
\]
contradicting the hypothesis.

To compute the test, let $\mu_1(z)\leqslant\mu_2(z)$ be the two smallest weights of violating out-edges of $z$, and 
\[
a(u)\coloneqq \min_{z\ne u}\bigl(\dist_{\mathcal{F}}(u,z)+\mu_1(z)\bigr),
\]
which costs $\mathcal{O}(n)$ per $u$. A violating edge $(u,v)$ passes exactly when 
\[
w(u,v)\leqslant\min\{a(u),\mu'(u)\},
\]
where $\mu'(u)$ is $\mu_2(u)$ if $(u,v)$ is the chosen edge attaining $\mu_1(u)$ and $\mu_1(u)$ otherwise. The second minimum excludes the identifier of the chosen first edge, and may have the same weight. Missing minima and unreachable prefixes are treated as infinity. Each finite value compared is the weight of a represented path followed by one edge.
\end{proof}
We call this the forward test. A minimum-weight violating edge always satisfies the criterion, since $w(z,z')$ is at least its weight and distances are non-negative; Lemma~\ref{lem:minviol} is therefore a special case.

\begin{proposition}[Backward and bidirectional batch certification]\label{prop:backward}
An edge $(u,v)\in \mathcal{X}(\mathcal{F})$ is essential if
\[
w(u,v)\leqslant w(z,z')+\dist_{\mathcal{F}}(z',v)
\qquad\text{for all }(z,z')\in \mathcal{X}(\mathcal{F})\setminus\{(u,v)\}.
\]
All edges passing either this test or Proposition~\ref{prop:batch} can be found with $\mathcal{O}(n^2+m)$ path comparisons and $\mathcal{O}(n^2+m)$ total space, given the represented shortest paths in $\mathcal{F}$.
\end{proposition}
\begin{proof}
If $(u,v)$ is non-essential, take the last edge $(z,z')$ of $\pi(u,v)$ outside $\mathcal{F}$. It belongs to $\mathcal{X}(\mathcal{F})$ and differs from $(u,v)$. The remaining suffix lies in $\mathcal{F}$, and non-negativity gives 
\[
w(z,z')+\dist_{\mathcal{F}}(z',v)\leqslant w(\pi(u,v))<w(u,v),
\]
a contradiction. Equivalently, the result follows from Proposition~\ref{prop:batch} applied to the reversed graph. To compute the test, retain the first two violating in-edges at each head (excluding the first edge identifier from the second minimum), and minimise over all heads other than $v$ for each destination $v$. Each finite comparison uses an edge followed by a represented suffix. Running both tests and taking the union preserves their asymptotic costs.
\end{proof}

\begin{corollary}[Sorting-free rounds]\label{cor:rounds}
Initialise $\mathcal{F}\gets \mathcal{F}_1^\pm$. In each round compute APSP of $(\mathcal{V},\mathcal{F})$ by base \PRR, compute $\mathcal{X}(\mathcal{F})$, stop if it is empty, and otherwise add to $\mathcal{F}$ all edges satisfying Proposition~\ref{prop:batch}, or all edges passing either test in Proposition~\ref{prop:backward}. For non-negative weights this computes APSP and $\Ess$ correctly, using no sorting, in $\mathcal{O}\bigl(i\,(n^2+nm^*+m)\bigr)$ time and $\mathcal{O}(n^2+m)$ space, where 
\[
i\leqslant 1+m^*-|\mathcal{F}_1^\pm|\leqslant\max\{1,m^*\}
\]
is the number of rounds, including the final certifying round.
\end{corollary}
\begin{proof}
By Lemma~\ref{lem:nearest} and Propositions~\ref{prop:batch}--\ref{prop:backward}, $\mathcal{F}\subseteq\Ess$ throughout; each nonfinal round adds at least one edge. Hence 
\[
i-1\leqslant m^*-|\mathcal{F}_1^\pm|.
\]
If $m>0$, $\mathcal{F}_1^\pm$ is nonempty; otherwise exactly one round suffices. Base \PRR{} on $\mathcal{F}\subseteq\Ess$ costs 
\[
\mathcal{O}(n(n+|\mathcal{F}|))=\mathcal{O}(n^2+nm^*),
\]
the scan of excluded edges $\mathcal{O}(m)$, and the batch test $\mathcal{O}(n^2+m)$. When $\mathcal{X}(\mathcal{F})=\emptyset$, Proposition~\ref{prop:cert} gives correctness.
\end{proof}

\paragraph{Rounds followed by repair.} For $n\geqslant2$, initialise $\mathcal{F}\gets \mathcal{F}_1^\pm$ and apply the forward or bidirectional procedure of Corollary~\ref{cor:rounds}. Stop the certification rounds as soon as 
\[
|\mathcal{X}(\mathcal{F})|\leqslant(n^2+n|\mathcal{F}|)/\log_2 n
\]
and perform a single repair. Since $\mathcal{F}\subseteq\Ess$, the threshold satisfies the residual bound of Corollary~\ref{cor:weak}. Computing APSP on the repaired subgraph, with the current APSP computation reused, therefore costs $\mathcal{O}(n^2+nm^*+m)$ time. The total time is $\mathcal{O}(i_h(n^2+nm^*+m))$, where $i_h$ counts the APSP computations. The following families delimit the guarantees of the round procedures and of this hybrid.

\begin{proposition}[SerialBridge: separation of the two batch rules]\label{prop:serial}
For each $k\geqslant2$ there is a strongly connected graph with positive weights, $n=3k$, $m=k^2+3k$ and $m^*=5k$, for which forward-only batch certification requires exactly $k+1$ rounds, while the union of the two tests requires exactly two rounds.
\end{proposition}
\begin{proof}
We take a directed $k$-cycle $A$ and $k$ disjoint directed two-cycles $B_i$ ($1\leqslant i\leqslant k$), with all cycle edges of weight $1$. Add an arc $e_i\coloneqq (a_0,b_i)$ of weight $k+2+i$ to a designated vertex of each $B_i$, and its reverse of weight $2k+3$. Complete $A$ internally with arcs of weight $k+1$. The added internal arcs are strictly dominated by the cycle; each bridge is the unique arc in its direction across the cut separating $B_i$ from the rest. The cycle edges are essential as well. This gives the stated counts, and $\mathcal{F}_1^\pm$ consists precisely of the cycle edges. All omitted internal arcs are dominated already, so $\mathcal{X}(\mathcal{F})$ consists of the omitted bridges throughout.

Every forward round admits at most the lightest remaining outgoing bridge from $a_0$, because a lighter omitted bridge at that tail violates the forward inequality. This lightest bridge passes: the other outgoing bridges are no lighter, and return bridges are heavier. Each return bridge passes in the first round, since its tail cannot reach any other violating tail in $\mathcal{F}_1^\pm$. Thus the forward rule adds exactly one outgoing bridge per nonfinal round. In the first round of the backward rule every outgoing bridge passes, since no other violating head can reach its head within $\mathcal{F}_1^\pm$. The union therefore inserts every bridge in one round. The extra certifying round gives the counts.
\end{proof}

\begin{proposition}[OpposedCycles: a tight round bound for both tests]\label{prop:opposed}
For each $k\geqslant2$, there is a strongly connected positive-weight graph with 
\[
n=2k,\quad m=2k(k-1)+k+1\quad \text{and}\quad m^*=3k+1
\] 
on which both the forward rule and the union of the two batch rules require exactly $k+1$ rounds. In particular, the bound of Corollary~\ref{cor:rounds} is asymptotically tight even with bidirectional certification and $m^*=\Theta(n)$ on dense graphs.
\end{proposition}
\begin{proof}
We take disjoint cycles on $a_0,\ldots,a_{k-1}$ and $b_0,\ldots,b_{k-1}$, with arcs $a_i\to a_{i-1}$ and $b_i\to b_{i+1}$ (indices modulo $k$), all of weight $2$. Add forward bridges $e_i\coloneqq (a_i,b_i)$ of weight $10k+3i$, and a single return bridge $(b_0,a_0)$ of weight $100k$. Complete both cycles internally with all missing arcs of weight $2k+1$. These last arcs are strictly dominated by cycle paths and can be discarded in shortest-path calculations. The cycle arcs are essential by minimal weight; the return bridge is essential as the only arc from the second cycle to the first. For $e_i$, any path using exactly one forward bridge $e_j$ has weight at least $10k+3j+4((i-j)\bmod k)$, where the residue is in $\{0,\ldots,k-1\}$. For $j<i$ this exceeds $10k+3i$ by $i-j$; for $j>i$ it also exceeds $10k+3i$. Any path using more than one forward bridge must use the return bridge and is heavier still. Hence all $e_i$ are essential. Counting gives the claimed $m$ and $m^*$.

The initial $\mathcal{F}_1^\pm$ is precisely the two cycles. Throughout, $\mathcal{X}(\mathcal{F})$ consists of omitted bridges. The return bridge passes the forward test in the first round, since its tail cannot reach the first cycle in the initial subgraph. Suppose the missing forward bridges at the beginning of a round are $e_j,\ldots,e_{k-1}$. The lightest, $e_j$, passes the forward test by non-negativity and minimality among missing edges. For each $i>j$, the still missing $e_{i-1}$ prevents $e_i$ from passing either test: the two cycle arcs of weight $2$ witness
\[
\dist_{\mathcal{F}}(a_i,a_{i-1})+w(e_{i-1})\leqslant2+w(e_{i-1})<w(e_i),
\quad
w(e_{i-1})+\dist_{\mathcal{F}}(b_{i-1},b_i)\leqslant2+w(e_{i-1})<w(e_i).
\]
Thus exactly one forward bridge is added per nonfinal round even by the union rule. After $k$ such rounds all essential edges are present, and one final round certifies completion. The result is a lower bound for these batch procedures, not for arbitrary path-comparison algorithms. In fact, for both SerialBridge and OpposedCycles, $\mathcal{X}(\mathcal{F}_1^\pm)=\Ess\setminus \mathcal{F}_1^\pm$ has size $\mathcal{O}(n)$; the nearest-neighbour repair of Corollary~\ref{cor:nearest} solves both families in $\mathcal{O}(n^2)$ time.
\end{proof}

\begin{figure}[!htbp]
\centering
\begin{tikzpicture}[x=1cm,y=1cm]
  \node[graphpanel] at (2.3,2.8) {(a) SerialBridge};
  \node[graphvertex] (a0) at (1.5,0) {$a_0$};
  \node[graphvertex] (a1) at (0,0.8) {$a_1$};
  \node[graphvertex] (a2) at (0,-0.8) {$a_2$};
  \draw[grapharc] (a0) -- (a1);
  \draw[grapharc] (a1) -- (a2);
  \draw[grapharc] (a2) -- (a0);
  \node[font=\small] at (0.55,0) {$A$};
  \foreach \i/\yy in {1/1.65,2/0,3/-1.65}{
    \node[graphvertex] (b\i) at (3.65,\yy) {$b_\i$};
    \node[graphvertex] (d\i) at (4.85,\yy) {};
    \draw[grapharc] (b\i) to[bend left=24] (d\i);
    \draw[grapharc] (d\i) to[bend left=24] (b\i);
    \draw[graphfocus] (a0) to[bend left=12] node[graphlabel,above,sloped] {$e_\i$} (b\i);
    \draw[grapharc] (b\i) to[bend left=12] (a0);
    \node[font=\footnotesize] at (5.4,\yy) {$B_\i$};
  }
  \begin{scope}[xshift=8.0cm]
    \node[graphpanel] at (1.8,2.8) {(b) OpposedCycles};
    \foreach \i in {0,1,2}{
      \node[graphvertex] (A\i) at ({1.65*\i},1.15) {$a_\i$};
      \node[graphvertex] (B\i) at ({1.65*\i},-1.15) {$b_\i$};
      \draw[graphfocus] (A\i) -- node[graphlabel,right] {$e_\i$} (B\i);
    }
    \draw[grapharc] (A1) -- (A0);
    \draw[graphfocus] (A2) -- node[graphlabel,above] {$2$} (A1);
    \draw[grapharc] (A0) to[bend left=36] (A2);
    \draw[grapharc] (B0) -- (B1);
    \draw[graphfocus] (B1) -- node[graphlabel,below] {$2$} (B2);
    \draw[grapharc] (B2) to[bend left=36] (B0);
    \draw[grapharc] (B0) to[bend left=32] (A0);
  \end{scope}
  \node[font=\footnotesize] at (2.55,-2.45) {rounds: $k+1$ (forward), $2$ (union)};
  \node[font=\footnotesize] at (9.65,-2.45) {rounds: $k+1$ (both rules)};
\end{tikzpicture}
\caption{SerialBridge and OpposedCycles for $k=3$ (only essential edges are shown). In (a), cycle edges have weight $1$, bridges $e_i$ have weight $k+2+i$, and their reverses have weight $2k+3$. In (b), cycle edges have weight $2$, bridges $e_i$ have weight $10k+3i$, and the return edge $(b_0,a_0)$ has weight $100k$. The highlighted cycle edges in (b) witness the blocking of $e_2$ by $e_1$ in the two tests.}
\label{fig:bridges}
\end{figure}
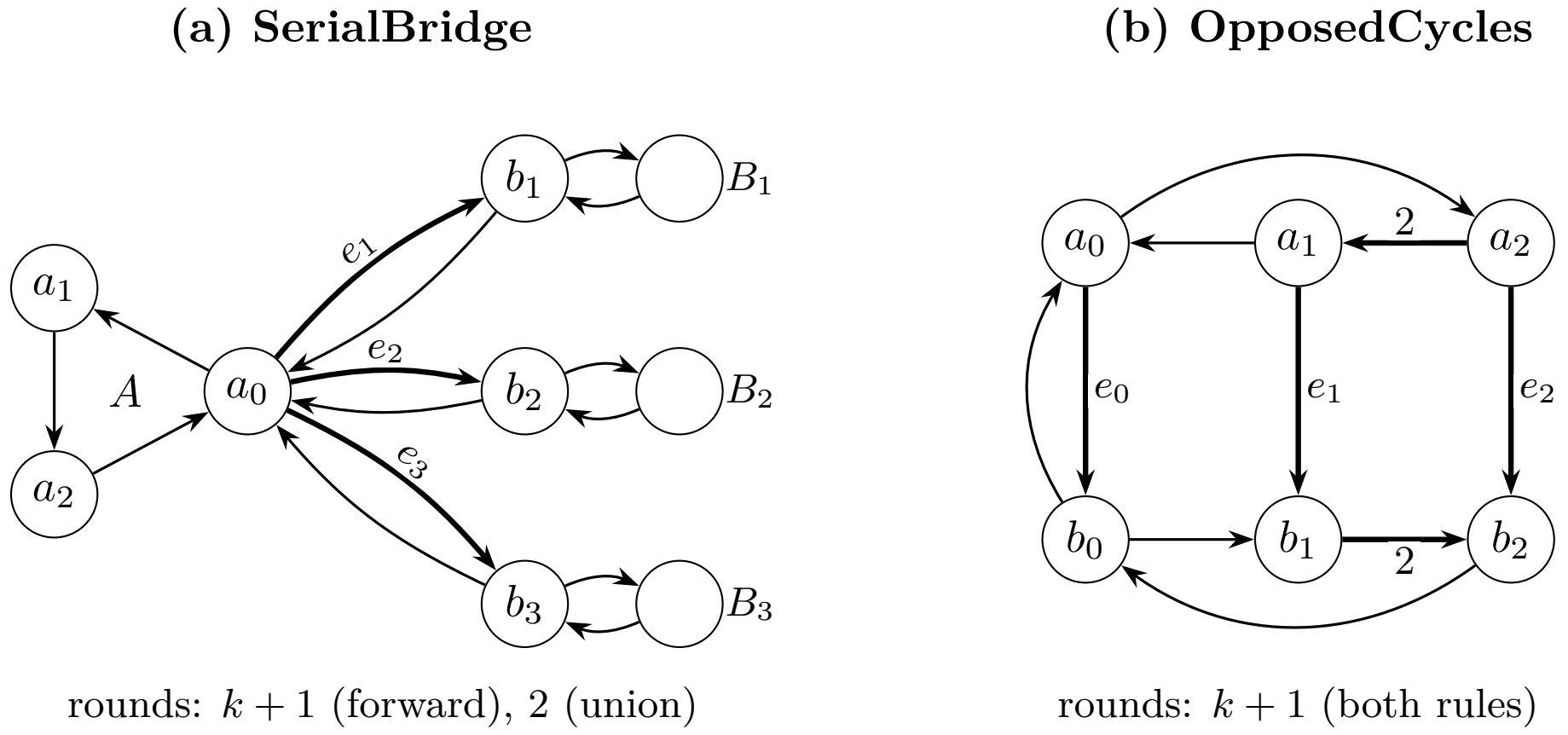

The essential skeletons of the two constructions are shown in Figure~\ref{fig:bridges}.

\begin{proposition}[OpposedCycles$^+$: a barrier for rounds followed by repair]\label{prop:opposedplus}
Obtain the graph OpposedCycles$^+$ from the graph of Proposition~\ref{prop:opposed} as follows: for every ordered pair $(x,y)$ of vertices on different cycles that is not already an arc, add an arc of weight $\dist(x,y)+1$, where $\dist$ is the distance in OpposedCycles. The result is the complete digraph, with 
\[
n=2k,\quad m=2k(2k-1)\quad \text{and} \quad m^*=3k+1.
\] 
Then:
\begin{enumerate}
\item distances, canonical paths and essential edges are those of OpposedCycles;
\item both the forward rule and the union of the two batch rules certify exactly the same edges in each round as on OpposedCycles. Hence, after round $r$ ($1\leqslant r\leqslant k$), 
\[
\mathcal{F}=\mathcal{F}_1^\pm\cup\{(b_0,a_0),e_0,\ldots,e_{r-1}\},
\]
and both procedures need $k+1$ rounds;
\item for this $\mathcal{F}$, 
\[
|\mathcal{X}(\mathcal{F})|=(k-r)^2;
\]
\item any procedure that runs these rounds until $|\mathcal{X}(\mathcal{F})|\leqslant t_{\mathrm{lim}}$ and then repairs needs at least $k-\lfloor\sqrt{t_{\mathrm{lim}}}\rfloor$ rounds. With 
\[
t_{\mathrm{lim}}\coloneqq (n^2+n|\mathcal{F}|)/\log_2 n \quad\text{and}\quad |\mathcal{F}|\leqslant 3k+1
\] 
this is $k-\mathcal{O}(k/\sqrt{\log n})=\Theta(n)$.
\end{enumerate}
\end{proposition}
\begin{proof}
(1) Every added arc is strictly dominated by a path of OpposedCycles. Each such arc is heavier than a cycle edge, so $\mathcal{F}_1^\pm$ is still the union of the two cycles.

\emph{Distances between the cycles.} The minimum weight of a path of OpposedCycles from $a_u$ to $b_v$ whose only forward bridge is $e_l$ is
\[
g(l)\coloneqq 10k+3l+2((u-l)\bmod k)+2((v-l)\bmod k).
\]
Paths with more forward bridges use the return bridge and are heavier. Let $\mu\coloneqq \min(u,v)$.
\begin{itemize}
\item For $l\leqslant\mu$, 
\[
g(l)=10k+2u+2v-l,\quad \text{so}\quad g(l)\geqslant g(\mu)+(\mu-l).
\]
\item For $l>\mu$, at least one of the residues wraps around. Then 
\[
g(l)\geqslant 12k+l+2\min(u,v),
\]
which exceeds $g(\mu)\leqslant 10k+2u+2v-\mu$, because $2\max(u,v)-\mu<2k$.
\end{itemize}
Hence 
\[
\dist(a_u,b_v)=10k+2u+2v-\mu.
\]
The minimiser $l=\mu$ is unique, and every other bridge gives weight at least $\dist(a_u,b_v)+1$.

(2) Enlarging the set of violating edges can only make the certification tests more restrictive. For the same $\mathcal{F}$, the violating edges of OpposedCycles$^+$ contain those of OpposedCycles, so any common edge that passes a test here also passes it there. No added arc can pass, by Propositions~\ref{prop:batch} and~\ref{prop:backward}. At the start of the round indexed by $r+1$, assume the first $r$ forward bridges have been certified, and the return bridge is present if $r\geqslant1$; for $r=0$ take $\mathcal{F}\coloneqq \mathcal{F}_1^\pm$. By the proof of Proposition~\ref{prop:opposed}, at most $e_r$ (and, when $r=0$, the return bridge) can be certified. Conversely, if $\min(u,v)<r$, the shortest skeleton path from $a_u$ to $b_v$ uses $e_{\min(u,v)}\in \mathcal{F}$, and hence any omitted added edge with these endpoints is strictly dominated in $\mathcal{F}$. Thus every violating edge from the first cycle to the second other than $e_r$ has $u,v\geqslant r$ and $(u,v)\ne(r,r)$, giving weight at least $10k+3r+3$. Violating edges in the opposite direction have weight at least $100k$ and the internal added edges are already dominated. Since $e_r$ is essential and omitted, it belongs to $\mathcal{X}(\mathcal{F})$ and is its minimum-weight edge. Being a minimum-weight violating edge, $e_r$ passes the forward test of Proposition~\ref{prop:batch}.

The return bridge passes the forward test in the first round. From $b_0$, every other violating edge whose tail is reachable in $\mathcal{F}_1^\pm$ is an added arc from the second cycle to the first, of weight greater than $100k$. By induction on $r$ the two runs coincide.

(3) Take $\mathcal{F}$ as in (2).
\begin{itemize}
\item Omitted arcs inside a cycle are strictly dominated by cycle paths.
\item Every omitted cross arc from the second cycle to the first is strictly dominated through the return bridge. Indeed, the path using this bridge and the two cycle segments has weight at most $100k+4(k-1)$; any path using more than one cross arc in this direction must also use a forward bridge and is heavier.
\item An omitted cross arc $(a_u,b_v)$ with $\mu=\min(u,v)<r$ is strictly dominated through $e_\mu$.
\item An added arc $(a_u,b_v)$, $u\ne v$, has weight $\dist(a_u,b_v)+1$. If $\mu\geqslant r$, only bridges $e_l$ with $l<r\leqslant\mu$ are available. By the formula above, 
\[
\dist_{\mathcal{F}}(a_u,b_v)\geqslant\dist(a_u,b_v)+1=w(a_u,b_v),
\]
so the arc is violating.
\end{itemize}
Together with the missing bridges $e_r,\ldots,e_{k-1}$, which weigh exactly $\dist(a_u,b_u)$ and are violating because they are essential and not in $\mathcal{F}$, the violating edges are the pairs $(u,v)\in\{r,\ldots,k-1\}^2$, that is $(k-r)^2$ edges.

(4) This follows from (3). The bound 
\[
t_{\mathrm{lim}}\leqslant (4k^2+2k(3k+1))/\log_2(2k)=\mathcal{O}(k^2/\log k)
\]
gives the asymptotic form.
\end{proof}

Each round computes APSP on $(\mathcal{V},\mathcal{F})$. Thus the hybrid procedure with explicit predecessor matrices takes $\Theta(n^3)$ time on this family. This is a limitation of the procedure, not a lower bound for arbitrary path-comparison algorithms: the two cycles and bridges allow a direct two-pass computation of the distances in $\mathcal{O}(n^2)$ time.

\section{Examples and limits}\label{sec:hard}
The preceding bounds depend on the residual size and on the positions of essential edges in incidence lists. The following examples separate these parameters and show why several natural ways of selecting a sparse subgraph do not uniformly yield a small residual.

\subsection{Prefixes, hubs and sampling}
\paragraph{InterleavedFan.} The graph $\mathrm{InterleavedFan}_k$ consists of a chain $c_0\to\cdots\to c_k$ of weight $w_0$, edges $c_k\to t_j$ of weight $jw_0$ ($1\leqslant j\leqslant k$), and edges $c_i\to t_j$ ($i<k$) of weight 
\[
(k-i+j)w_0+1+\epsilon,\quad 0\leqslant\epsilon<w_0-1,
\]
just above the distance. Here $\Depth_{c_k}=k$, so $\Depth=\Theta(n)$ and a certifying uniform out-prefix requires depth $k$; but $c_k\to t_j$ is the lightest in-edge of $t_j$, so $\BiDepth=1$, Proposition~\ref{prop:bidir} gives $\mathcal{O}(n^2)$ time, and one round of Corollary~\ref{cor:rounds} suffices.

\begin{proposition}[TwinCycle]\label{prop:twin}
Let $r\geqslant3$ and $n\coloneqq 2r$. $\mathrm{TwinCycle}_r$ consists of two directed cycles 
\[
a_0\to\cdots\to a_{r-1}\to a_0\quad \text{and}\quad b_0\to\cdots\to b_{r-1}\to b_0
\]
of edges of weight $2$, the bridges $a_i\to b_i$ and $b_i\to a_i$ of weight $w_b\coloneqq 2r+2$, and every other ordered pair $(u,v)$ with weight $\dist_S(u,v)+1$, where $\dist_S$ is the distance in the skeleton formed by the cycles and the bridges. Then $m=n(n-1)$ and $m^*=2n$. For any set of $h$ hubs and any $k$, after hub pruning (Proposition~\ref{prop:hub}) and with $\mathcal{F}_k^\pm$ formed in the pruned graph, $|\mathcal{X}(\mathcal{F}_k^\pm)|\geqslant2\binom{\ell}{2}$ with 
\[
\ell\coloneqq \max\bigl(0,\lfloor(r-h)/(h+1)\rfloor-2k\bigr);
\]
in particular $|\mathcal{X}(\mathcal{F}_k^\pm)|=\Theta(n^2)$ if $h=\mathcal{O}(1)$ and $k=o(n)$.
\end{proposition}
\begin{proof}
All skeleton distances are even. A shortest path inside a cycle follows it; a shortest path from $a_i$ to $b_j$ uses exactly one bridge $a_x\to b_x$ with $x$ in the cyclic interval from $i$ to $j$, since two bridges cost more than any detour along a cycle. Replacing each non-skeleton edge of a walk from $u$ to $v$ by a shortest skeleton path decreases its weight by one per replacement; a walk containing at least one such edge therefore weighs at least $\dist_S(u,v)+1$, so a non-skeleton edge $(u,v)$, of weight $\dist_S(u,v)+1$, is strictly dominated in a subgraph exactly when that subgraph contains a shortest skeleton path from $u$ to $v$; by parity, a hub $z$ removes it exactly when $z$ lies on such a path. In particular all skeleton edges are essential and no other edge is.

Projecting the hubs on their indices leaves a cyclic interval $\mathcal{I}$ of at least $\lfloor(r-h)/(h+1)\rfloor$ indices free of hubs; let $\mathcal{J}$ be $\mathcal{I}$ without its first and last $k$ indices. For $i\in \mathcal{J}$ the cycle edge out of $a_i$ and the shortcuts $a_i\to a_{i+d}$ with $i+d\in \mathcal{I}$ survive the pruning and weigh at most $2r-1<w_b$; there are at least $k$ of them, so neither the bridge nor any cross edge out of $a_i$ is among its $k$ lightest out-edges. Symmetrically for in-edges of $b_j$, $j\in \mathcal{J}$, and for the other cycle. Hence for $i$ before $j$ in $\mathcal{J}$ the edge $a_i\to b_j$ survives the pruning (its shortest paths use indices in $\mathcal{J}$), is not in $\mathcal{F}_k^\pm$, and is not dominated in $\mathcal{F}_k^\pm$, which contains no bridge with index in $\mathcal{J}$. The same holds for $b_i\to a_j$, which gives the bound.
\end{proof}
TwinCycle separates prefix-based and batch certification: $\mathcal{F}_1^\pm$ is the union of the two cycles, the minimum-weight violating edges are exactly the $2r$ bridges (every other cross edge weighs at least $w_b+3$), and Corollary~\ref{cor:rounds} stops after two rounds.

\begin{proposition}[Uniform edge sampling]\label{prop:sampling}
Let $G$ be the chain 
\[
c_0\to\cdots\to c_{n-1}
\]
with edges of weight $1$ and all shortcuts $c_i\to c_j$, $j\geqslant i+2$, of weight $j-i+1$, so that $m=\Theta(n^2)$ and $m^*=n-1$. If $\mathcal{F}$ contains each edge independently with a fixed probability $p\in(0,1)$, then
\[
\mathbb{E}\,|\mathcal{X}(\mathcal{F})|=(1-p)(n-1)+(1-p)\sum_{d=2}^{n-1}(n-d)(1-p^d)=\Theta(n^2).
\]
\end{proposition}
\begin{proof}
A path from $c_i$ to $c_j$ has weight $j-i$ plus the number of shortcuts it uses. A path using a shortcut thus cannot strictly dominate the edge $c_i\to c_j$ of weight $j-i+1$, and an excluded shortcut $c_i\to c_j$ is dominated in $\mathcal{F}$ exactly when all $j-i$ chain edges between its endpoints are in $\mathcal{F}$. Every missing chain edge is itself violating, contributing $(1-p)(n-1)$ in expectation. Each shortcut of span $d$ is violating with probability $(1-p)(1-p^d)$ by independence. Linearity of expectation gives the formula; for fixed $p$, the shortcut sum is quadratic.
\end{proof}
Hence the sampling lemma behind the minimum spanning tree algorithm of~\cite{KKT95} has no direct analogue for essential subgraphs: a useful sample would have to preserve paths rather than independent edges.

\subsection{The PortChain family}\label{app:port}
The next family illustrates a different obstruction: short prefixes may leave many shortcuts undominated even for choices of parameters that give logarithmic essential depth. A sparse core is joined to chains, and low-weight edges from the core to a hub and to decoys postpone the core edges in the outgoing lists.

Let $n_c\coloneqq \lfloor n/2\rfloor\geqslant4$, let $q$ and $\ell$ be integers with $1\leqslant q\leqslant n/4-1$ and $\ell\geqslant1$, and put $a\coloneqq q+5$. Form a core of $n_c$ vertices with three distinct out-neighbours per vertex (no loops) of weights in $[10^3 a,10^4 a)$, and add any missing arcs of a Hamiltonian cycle, with weights in $[5\cdot10^3 a,10^4 a)$. Add a hub $c$, decoys $u_1,\ldots,u_q$, arcs $c\to u_j$ of weight $j$, $y\to c$ of weight $1$ from every core vertex $y$, and $u_j\to 0$ of weight $10^7a$ to a fixed core vertex $0$. Partition the remaining vertices into disjoint directed chains of at most $\ell$ vertices, with unit-weight arcs and a unit-weight arc from the last vertex of each chain into a designated core entry. Add a return arc of weight $10^7a$ from each entry to the first vertex of its chain. Call this skeleton $S$. To obtain $G$, add $y\to u_j$ of weight $j+2+\epsilon$ ($0\leqslant\epsilon\leqslant2$) and every missing chain-to-core arc $(p,y)$ of weight $\dist_S(p,y)+1+\epsilon$ ($0\leqslant\epsilon<50$). Let $r$ be the largest number of chains assigned to the same entry.

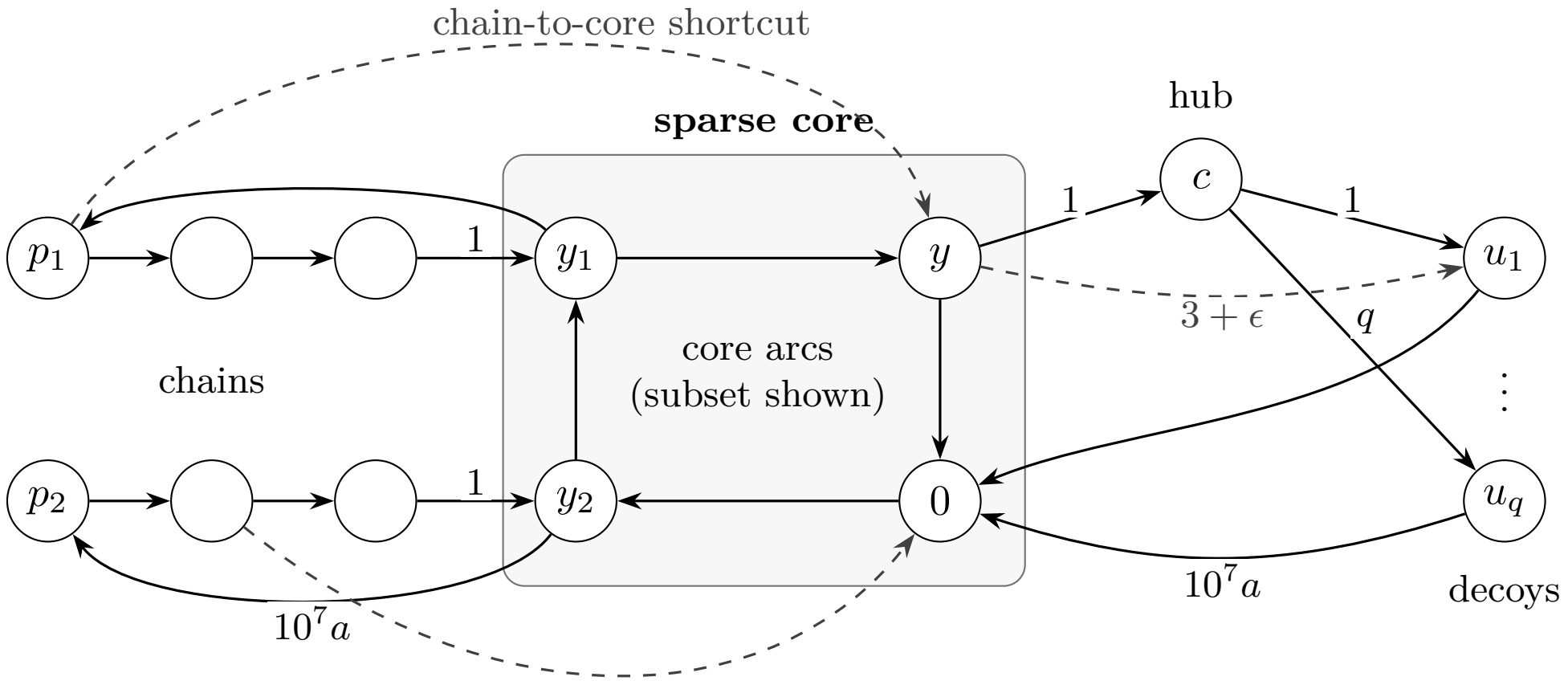
\begin{figure}[!htbp]
\centering
\begin{tikzpicture}[x=1cm,y=1cm]
  \draw[rounded corners=5pt,black!55,fill=black!3] (3.75,-1.7) rectangle (8.05,1.85);
  \node[font=\footnotesize\bfseries] at (5.9,2.08) {sparse core};
  \node[graphvertex] (v1) at (4.35,1.0) {$y_1$};
  \node[graphvertex] (v2) at (4.35,-1.0) {$y_2$};
  \node[graphvertex] (y) at (7.35,1.0) {$y$};
  \node[graphvertex] (zero) at (7.35,-1.0) {$0$};
  \draw[grapharc] (v1) -- (y);
  \draw[grapharc] (y) -- (zero);
  \draw[grapharc] (zero) -- (v2);
  \draw[grapharc] (v2) -- (v1);
  \node[font=\footnotesize,align=center] at (5.85,0) {core arcs\\(subset shown)};
  \foreach \i/\yy in {1/1,2/-1}{
    \node[graphvertex] (p\i) at (0,\yy) {$p_\i$};
    \node[graphvertex] (m\i) at (1.35,\yy) {};
    \node[graphvertex] (l\i) at (2.7,\yy) {};
    \draw[grapharc] (p\i) -- (m\i);
    \draw[grapharc] (m\i) -- (l\i);
    \draw[grapharc] (l\i) -- node[graphlabel,above] {$1$} (v\i);
  }
  \draw[grapharc] (v1) .. controls (3.6,1.7) and (0.75,1.65) .. (p1);
  \draw[grapharc] (v2) .. controls (3.6,-2.0) and (0.75,-2.0) .. node[graphlabel,below] {$10^7a$} (p2);
  \draw[graphheavy] (p1) .. controls (1.5,3.15) and (6.7,3.3) .. node[graphlabel,above,pos=0.58,,yshift=2pt] {chain-to-core shortcut} (y);
  \draw[graphheavy] (m2) .. controls (3.7,-2.9) and (6.0,-2.75) .. (zero);
  \node[graphvertex] (c) at (9.5,1.65) {$c$};
  \node[graphvertex] (u1) at (12,1.0) {$u_1$};
  \node[graphvertex] (uq) at (12,-1.0) {$u_q$};
  \draw[grapharc] (y) -- node[graphlabel,above] {$1$} (c);
  \draw[grapharc] (c) -- node[graphlabel,above] {$1$} (u1);
  \draw[grapharc] (c) -- node[graphlabel,above,,xshift=3pt] {$q$} (uq);
  \draw[graphheavy] (y) to[bend right=12] node[graphlabel,below,pos=.5] {$3+\epsilon$} (u1);
  \draw[grapharc] (u1) .. controls (10.9,-0.35) and (8.9,-0.35) .. (zero);
  \draw[grapharc] (uq) to[bend left=18] node[graphlabel,below] {$10^7a$} (zero);
  \node[font=\footnotesize] at (9.5,2.35) {hub};
  \node[font=\footnotesize] at (12,0) {$\vdots$};
  \node[font=\footnotesize] at (12,-1.75) {decoys};
  \node[font=\footnotesize] at (1.35,0) {chains};
\end{tikzpicture}
\caption{Schematic of PortChain, showing two chains with designated entries $y_1,y_2$, a subset of the core arcs, the hub $c$ and representative decoys. Solid edges belong to the skeleton $S$ (not necessarily to $\Ess$); dashed edges are examples of added, strictly dominated arcs. Chain edges and core-to-hub edges have weight $1$. Return edges from entries to chains and from decoys to vertex $0$ have weight $10^7a$. Core-to-decoy shortcuts have weight $j+2+\epsilon$, and added chain-to-core shortcuts have weight $\dist_S(p,y)+1+\epsilon$. Other edges of the same classes are omitted.}
\label{fig:portchain}
\end{figure}

The main edge classes of the construction are illustrated in Figure~\ref{fig:portchain}.

\begin{proposition}\label{prop:port}
For this family, $m=\Theta(n^2)$, $m^*=\mathcal{O}(n)$, and $\Depth\leqslant q+5+r$. For $1\leqslant k\leqslant q+1$, at most $(k-1)\ell+3$ of the outgoing chain-to-core edges of any chain vertex are either in $\mathcal{F}_k$ or strictly dominated in $\mathcal{F}_k$.
\end{proposition}
\begin{proof}
All added arcs are strictly dominated by skeleton paths, so the essential subgraph is contained in $S$, which has $\mathcal{O}(n)$ arcs. There are $\Theta(n)$ chain vertices, each with arcs to every core vertex, proving density. At a core vertex the entire out-degree is at most $4+1+q+r$; at the hub it is $q$, at a decoy it is one, and at a chain vertex only the unit-weight successor arc can be essential (all other outgoing arcs are added shortcuts). This successor is strictly lighter than all shortcuts, yielding the depth bound.

For $1\leqslant k\leqslant q+1$ the out-prefix of any core vertex contains only the hub and some decoys: their arc weights are below every core arc and return arc. Hence after entering the core a walk in $\mathcal{F}_k$ can reach at most one further core vertex, namely $0$, via the hub or a decoy. Before entering the core, a walk starting at a chain vertex $p$ follows its own chain, with at most $\ell$ possible departure vertices, each offering at most $k-1$ selected shortcuts in addition to its successor. It can therefore reach at most $(k-1)\ell$ shortcut heads, its chain's entry, and vertex $0$. Every chain-to-core arc selected or strictly dominated must have a reachable head. We thus obtain the stronger bound $(k-1)\ell+2$, and hence the stated bound.
\end{proof}
For sufficiently large $n$, take $q\coloneqq \lceil\log_2 n\rceil$ and $\ell\coloneqq q$ and choose the core entries independently and uniformly. The usual union bound on binomial tails yields $r=\mathcal{O}(\log n)$ with high probability: for $t\coloneqq \lceil c_0\log n\rceil$, 
\[
\Pr(r\geqslant t)\leqslant n_c\binom{n}{t}n_c^{-t}\leqslant n_c(en/(n_ct))^t.
\]
Thus the algorithm of Theorem~\ref{thm:adaptive} runs in $\mathcal{O}(n^2)$ time with high probability. For $k\leqslant q+1$, however, only $\mathcal{O}(\log^2 n)$ of the $n_c$ chain-to-core edges at each chain vertex are selected or dominated. The residual has size $\Theta(n^2)$, explaining why a one-shot repair from these short prefixes need not give a quadratic bound.

\section{Relation to earlier algorithms}\label{sec:related}
\paragraph{Essential subgraphs and global extraction.} \algname{short}~\cite[Sections~3.1--3.2]{McG95} identifies essential edges in increasing weight order and resumes Dijkstra computations on the growing certified subgraph, charging the processing of each certified edge at most once per source. \algname{branchchecking}~\cite[Figure~3 and Theorem~2]{Dui05} restricts candidate extensions by coherent inward and outward shortest-path trees; its inward-tree child lists are closely related to our lists $\ds{C}[x,u]$. Both methods retain global extraction and the $\mathcal{O}(n^2\log n)$ heap term. Duin's \algname{allpairs2} and \algname{allpairs3}~\cite{Dui07} use label correction and arc elimination, with an $\mathcal{O}(m\log n+nm_0)$ bound for DAGs under the stated tie convention. McGeoch~\cite[Section~2]{McG95} traces the essential-subgraph approach to Robert~\cite{Rob71}, whose structural principle underlies the maximum-hop construction of Section~\ref{sec:strict}.

\paragraph{Cooperative propagation.} The structural theorem of Brodnik and Grgurovi\v{c}~\cite[Theorem~2.2]{BG17} establishes rank dependencies between neighbouring shortest-path lists. The improved reloading step of~\cite[Section~4.1]{BG17} maintains pointers for certified edges and at most one additional candidate per weight-ordered list. The starving-edge criterion of~\cite[Section~5.1]{BG17} (see also~\cite[Section~4.1.5]{Grg25}) identifies phases in which two vertices have the same set of previously reported sources; after reversing orientation this is closely related to the settled-set equality used in our certified reporting. Their propagation step invokes a single-source solver on an auxiliary graph containing the certified edges and edges from an artificial source. In general these auxiliary graphs need not be acyclic. The resulting bound is $\mathcal{O}(m\log n+nt_{\mathrm{SSSP}}(n+1,m^*+n)+n^2)$~\cite[Theorem~4.9]{Grg25}. A linear-time solver for these auxiliary graphs would yield a bound asymptotically equivalent to ours. The recent deterministic SSSP bounds of~\cite{DMMSY25,DMSY26} are sub-sorting bounds in the comparison--addition model, not linear bounds in general. For example, substituting the 2026 bound 
\[
\mathcal{O}(m'\sqrt{\log n'}+\sqrt{m'n'\log n'\log\log n'})
\]
for $m'\coloneqq m^*+n$, $n'\coloneqq n+1$ gives a total SSSP contribution of order at most $n^2\sqrt{\log n\log\log n}$ when $m^*=\Theta(n)$, rather than a quadratic guarantee. The comparison concerns the guarantees supplied by the known upper bounds.

\paragraph{\algname{Report-and-Run}.} The \algname{Double-Pruned} variation of~\cite[Section~6.3]{KKM26} already defers all relaxations to the \algname{Report} phase, relaxes only reported edges, keeps the predecessor in the stack key, and observes that each source--edge pair yields a single fixed key and at most one insertion. It keeps tentative labels and an \algname{Initial Report} that scans every out-edge in every round. In \EPRR{}, the initial scan is restricted to certified edges and the remaining single-edge candidates come from weight-sorted out-lists. The guarded, ordered seed phase ensures that only essential edges initiate pushes (Lemma~\ref{lem:D}), giving $\mathcal{O}(nm^*)$ propagation work (Theorem~\ref{thm:time}). Tentative labels can be dispensed with, as the fixed-point argument ensures exact tops at \algname{Run}. \algname{Bulldoze} and \algname{Double-Pruned}, including their combination, retain the $\mathcal{O}(n(n+m))$ guarantee in~\cite[Section~6]{KKM26}.

\paragraph{Acyclic graphs.} In~\cite[Theorems~2.5--2.6]{HY26}, Hengirmen and Y\i ld\i z solve APSP on DAGs with real weights by processing vertex pairs in increasing topological span and choosing the smaller of the already certified outgoing and incoming lists at the two endpoints. Their essential edges are the strictly essential edges in our terminology. Writing $\deg^+_0(u)$ and $\deg^-_0(v)$ for the final out- and in-degrees in that subgraph, their bound is $\mathcal{O}(n^2+s_0)$, where $s_0\coloneqq \sum_{u,v}\min(\deg^+_0(u),\deg^-_0(v))=m_0^2/n+n\sigma\leqslant nm_0$, and $\sigma$ is the population covariance of the functions $t\mapsto|\{u:\deg^+_0(u)\geqslant t\}|$ and $t\mapsto|\{v:\deg^-_0(v)\geqslant t\}|$ on the uniform threshold set $\{1,\ldots,n\}$. This recurrence needs no weight sorting.

Although stated for numerical distances, the recurrence admits a path-comparison implementation: we store a represented path per reachable pair and compare concatenations, handling unreachable pairs separately. With the maximum-hop convention, each subpath of a canonical path is canonical, and its edges are strictly essential; with the minimum-hop convention of Section~\ref{sec:prelim}, they are optimal. Thus for a canonical path of at least two edges, either decomposition contains a canonical candidate. We consider the direct edge separately, compare candidates by weight, signed hop count and predecessor identifier (in the original labelling), and store the witness by extending the canonical prefix to the selected predecessor, computed at smaller topological span. The minimum-hop bound uses the degrees of the optimal-edge subgraph and $m^*$ instead of $m_0$. With an edge-lookup matrix and one witness per reachable pair, space is $\mathcal{O}(n^2+m)$. The sorting-free bounds therefore hold for canonical outputs even with negative weights; \EPRR{} addresses the case where cycles preclude a topological dependency order.

\paragraph{Candidate restrictions and other models.} Jakobsson~\cite{Jak91} studies tree-based mixed propagation for transitive closure. Karger, Koller and Phillips~\cite[Section~2.4]{KKP93} attribute to Jakobsson an improved \algname{Hidden Paths} variant that generates multi-edge candidates only when their proper subpaths are optimal, with time bound $\mathcal{O}(c+n^2\log n)$ for $c$ candidates. \algname{branchchecking} is another close weighted precedent. Our condition on the last edge of a multi-edge candidate is weaker; it is used to charge stack operations, not to compare numbers of candidates. The conjecture on the comparison count of \algname{Improved Hidden Paths} in~\cite[Section~5]{KKP93} is not settled by our time bound. For non-negative integer weights bounded by $a$, a bucket implementation in the style of Dial~\cite{Dia69} gives \algname{Hidden Paths} in $\mathcal{O}(an+m^*n)$ time~\cite[Section~2.4]{KKP93}; thus $\mathcal{O}(n^2+nm^*)$ is already known when $a\leqslant n$ in that setting. Pettie~\cite{Pet04} shares a component hierarchy among the single-source computations and obtains $\mathcal{O}(nm+n^2\log\log n)$ time in the broader comparison--addition model; an algorithm that Pettie classifies as non-uniform performs $\mathcal{O}(nm\log\alpha(m,n))$ comparisons and additions~\cite{Pet02b}, with $\alpha$ an inverse-Ackermann function, and hierarchy-type single-source algorithms need $\Omega(m+n\log n)$ time~\cite{Pet04}. These bounds depend on $m$, not $m^*$. Other related bounds concern DAGs~\cite{Chu07,BG17,Dui07,LPS22}, random weights~\cite{PSSZ13,WZ13}, and incremental problems~\cite{NPR14}. Weight-ordered adjacency lists also occur in Spira's and Moffat--Takaoka's methods~\cite{MT87}.

\paragraph{Certificates and repair.} The classical sufficiency test of Frieze and Grimmett~\cite[Section~4]{FG85} uses the $\min\{n-1,20\log n\}$ lightest out-edges per vertex and a global threshold comparing the largest computed distance with the lightest omitted edge; on failure it invokes Floyd's algorithm (see also~\cite{HZ85,LR89}). For suitable random weights on complete graphs, the $20\log_2n$ lightest out-edges of each vertex contain all optimal edges with high probability~\cite[Theorem~2.6]{KKP93}. The use of optimal edges as certificates~\cite{KKP93,McG95} has an analogue in spanning-tree verification~\cite{Kom85}. The use of incoming and outgoing ordered lists has a precedent in the forward-backward SSSP algorithm of Wilson and Zwick~\cite{WZ13}. Our certificate-based results give deterministic per-instance guarantees for repair, adaptive prefix selection and batch certification. The lower bounds on the number of rounds concern these rules, not the general APSP problem.

\section{Open problems}\label{sec:open}
The main question is whether APSP in general non-negative digraphs admits a deterministic $\mathcal{O}(n^2+nm^*+m)$ time bound in the path-comparison model. The acyclic case is covered by the recurrence of~\cite{HY26}. Corollary~\ref{cor:weak} gives a sufficient residual-size condition for eliminating the sorting term; Proposition~\ref{prop:opposedplus} shows that the batch rules alone cannot ensure it in a constant number of rounds. Two related questions are whether the set of violating edges can be maintained as the certified graph grows without recomputing APSP in every round, and whether stronger certification rules yield a bounded number of such computations.

On the lower-bound side, it is open whether a dense family with $m^*=\mathcal{O}(n)$ requires $\omega(n^2)$ path comparisons. Another question is for which parameter ranges $\Omega(n\,m_0(\QuotG))$ is a matching worst-case comparison lower bound for the contraction algorithm. For arbitrary real weights, it remains to determine whether the potential walks can be obtained in near-linear or essential-edge-sensitive time without a small-$\lambda$ assumption. It would also be of interest to compare the number of comparisons of \EPRR{} with that of \algname{Improved Hidden Paths}~\cite{KKP93,Jak91} and to combine the certification rules with the $k$-\algname{nearest-vertices} and \algname{Bulldoze} variants of~\cite{KKM26}.

\paragraph{Use of AI tools.} The authors directed the research, assessed the mathematical results, and made the scientific and editorial decisions underlying this article. Generative AI tools, OpenAI's ChatGPT (GPT-6.2) and Anthropic's Claude (Opus 5.5), were used throughout the investigation to assist with mathematical exploration, algorithm design, proof development and checking, bibliographic research, and manuscript preparation. The authors take full responsibility for the content of the article.

% Slightly tighter leading within the reference list, with unchanged font size.
\renewcommand{\bibliofont}{\footnotesize\linespread{0.95}\selectfont}

\end{document}